\documentclass[aip, jcp, amsmath, amssymb, reprint, floatfix]{revtex4-1}

\usepackage{amsmath}
\usepackage{newtxtext}

\usepackage{newtxmath}

\usepackage[version=3]{mhchem}
\usepackage{graphicx}
\usepackage{subfigure}
\usepackage{siunitx}
\usepackage{float}
\usepackage{xspace}
\usepackage{enumitem}
\usepackage{tabularx}
\usepackage[frozencache,cachedir=.]{minted}
\usepackage{multirow}
\usepackage{booktabs}
\usepackage{xr}
\usepackage[hidelinks]{hyperref}
\usepackage{cleveref}
\usepackage[textsize=small]{todonotes}
\renewcommand{\bibsection}{\section*{\refname}}

\begin{document}

\title{Beyond Mean-Field Charge Regulation in Weak Polyelectrolytes}

\author{David Beyer}
\email{david.beyer@mpinat.mpg.de}
\affiliation{Department of Theoretical and
Computational Biophysics, Max Planck Institute for Multidisciplinary Sciences, D-37077 Göttingen, Germany}

\date{\today}

\begin{abstract}
Weak polyelectrolytes are macromolecules with weakly acidic or basic groups, whose ionization depends on the pH and the local electrostatic environment (charge regulation).
Their pH-dependent ionization deviates from the ideal Henderson–Hasselbalch behavior of the corresponding small-molecule acids or bases in dilute solutions. 
These deviations are commonly attributed to two effects: (1) the Donnan effect, i.e., the pH difference between coexisting phases caused by a Donnan potential, and (2) the polyelectrolyte effect, which collectively denotes all effects of electrostatic interactions beyond the Donnan potential.
Here, we derive a theory of charge regulation in weak polyelectrolyte solutions that resolves the polyelectrolyte effect into its physical origins.
We treat electrostatic fluctuations with the Gibbs--Bogoliubov--Feynman variational principle, thereby extending the renormalized Gaussian fluctuation theory of Wang and co-workers [Z.-G.~Wang, Phys.\ Rev.\ E \textbf{81}, 021501 (2010); K.~Shen and Z.-G.~Wang, J.\ Chem.\ Phys.\ \textbf{146}, 084901 (2017)] to weak polyelectrolytes.
For a bulk solution under dialysis, an Edwards--Singh variational treatment of chain conformation results in tractable self-consistent equations and a transparent expression for the effective $\mathrm{p}K_{\mathrm{a}}$ of each monomer.
This expression shows that the polyelectrolyte effect consists of two competing contributions: screened intrachain repulsion, which suppresses ionization, and the interaction of ionized monomers with their ionic atmosphere, which enhances it.
In addition to the Donnan potential, which suppresses ionization, the theory also identifies a Born solvation contribution, which arises when the permittivities of coexisting phases differ and can either suppress or enhance ionization.
Because the framework developed here is inexpensive to evaluate and readily extended to intrinsically disordered proteins, it opens a route to studying charge regulation and pH-controlled phase separation in synthetic and biological macromolecules.
\end{abstract}

\maketitle

\section{Introduction}

Experimental and theoretical research has revealed the importance of reversible acid-base equilibria in a wide range of soft matter systems,\cite{landsgesellSimulationsIonizationEquilibria2019} including weak polyelectrolyte solutions,\cite{landsgesellGrandReactionMethodSimulations2020} hydrogels,\cite{tanakaPhaseTransitionsIonic1980, longoNonmonotonicSwellingSurface2014, 
tangSwellingBehaviorsHydrogels2020,landsgesellPHDependentSwellingWeak2022, zhengChargeRegulationPolyelectrolyte2023} brushes,\cite{israelsTheoryGraftedWeak1994,lyatskayaAnalyticalSelfConsistentFieldModel1995,ferrand-drakedelcastilloLargeChangesProtonation2020,balzerElectroresponseWeakPolyelectrolyte2023,beyerExplainingGiantApparent2023} complex coacervates,\cite{zhengPhaseSeparationPolyelectrolytes2021, stanoSequestrationSmallIons2024, celoraDiffusiveDynamicsElectrochemical2025} nanoparticles and globular proteins,\cite{wittemannAdsorptionProteinsSpherical2003,lundChargeRegulationProteins2005, biesheuvelModifiedBoxModel2005, lundChargeRegulationBiomolecular2013, curkChargeRegulationEffects2021,bakhshandehTheoryChargeRegulation2022,pinedaPatchyChargeDistribution2025} and biomolecular condensates.\cite{kingMacromolecularCondensationOrganizes2024,daiBiomolecularCondensatesRegulate2024,ausserwogerBiomolecularCondensatesSustain2026, wengMolecularOriginsPH2026, rekhiBiomolecularCondensatesAct2026}
The common characteristic of these diverse systems is that they contain fluctuating charges that dynamically respond to perturbations in their local environment, such as electrostatic interactions with charged macromolecules \cite{ratheeRoleAssociativeCharging2018,pinedaChargeRegulationTriggers2024,beyerChargeRegulationEffects2025} or pH gradients.\cite{landsgesellGrandReactionMethodSimulations2020,daiBiomolecularCondensatesRegulate2024,ausserwogerBiomolecularCondensatesSustain2026, wengMolecularOriginsPH2026}
This ``charge regulation'' leads to effects such as adsorption on the wrong side of the isoelectric point,\cite{lunkadBothChargeRegulationChargePatch2022} giant apparent $\mathrm{p}K_{\mathrm{a}}$ shifts,\cite{ferrand-drakedelcastilloLargeChangesProtonation2020,beyerExplainingGiantApparent2023} and a marked enhancement of the effective interactions between macromolecules.\cite{lundChargeRegulationProteins2005,ratheeRoleAssociativeCharging2018,beyerChargeRegulationEffects2025}

Many charge-regulating systems consist of weak polyelectrolytes,\cite{landsgesellSimulationsIonizationEquilibria2019} i.e., macromolecules that carry weakly acidic or basic functional groups and are therefore pH-responsive. 
For isolated weak acids in dilute solution, the Henderson--Hasselbalch equation gives the degree of ionization $\alpha$ using the chemistry-specific $\mathrm{p}K_{\mathrm{a}}$ value and the pH value:\cite{landsgesellSimulationsIonizationEquilibria2019}
\begin{align}
    \alpha = \frac{1}{1+10^{\mathrm{p}K_{\mathrm{a}}-\mathrm{pH}}}.
    \label{eq:ideal_henderson_hasselbalch}
\end{align}
For weak polyelectrolytes, this equation does not hold, because intra- and intermolecular electrostatic interactions make the ionization strongly nonideal, the so-called ``polyelectrolyte effect.''\cite{landsgesellGrandReactionMethodSimulations2020}
Even for single chains, this effect is difficult to describe, because weak polyelectrolyte ionization and chain swelling are inherently coupled.

To predict the behavior of isolated weak polyelectrolyte chains, a large number of analytical and computational approaches has been developed. 
In the simplest class of models, the back-coupling of the ionization state on the chain conformation is completely neglected.\cite{koperProtonBindingLinear2010}
The theoretical description then reduces to an Ising-like site-binding model with effective Debye--Hückel interactions.
Such models have been solved using transfer matrix methods,\cite{koperProtonBindingLinear2010} variational approaches,\cite{burakChargeRegulationInteracting2004} exact enumeration of all microstates\cite{netzChargeRegulationWeak2002,burthComparisonBeadSpringSiteBinding2025} and Monte Carlo sampling.\cite{zhouGaussianchainModelTreating2002}
More sophisticated versions of the site-binding approach also exist, which account for solvation effects \cite{gallegosThermodynamicNonidealityCharge2021} or a discrete set of chain conformations.\cite{garcesIonizationEquilibriaConformational2006}
Alternative single-chain approaches that account for both chain conformation and ionization include variational single-chain theories,\cite{jonssonTitratingPolyelectrolytesVariationalCalculations1996, ghoshInterplayDistinctModes2025, beyerSequenceSpecificTheoryChargeRegulating2026} liquid-state theory,\cite{gallegosHierarchicalModelWeak2023} and constant-pH simulations.\cite{reedMonteCarloStudy1992, landsgesellSimulationWeakPolyelectrolytes2017, grunewaldTitratableMartiniModel2020, ahoScalableConstantPH2022, briandConstantPHSimulation2025, kohnkeConstantPHSimulation2025}

Although single-chain theories are conceptually important, most applications concern multichain systems at finite polymer concentration, such as weak polyelectrolyte solutions, hydrogels, and coacervates.
In these systems, not only intrachain interactions, but also interchain interactions play an important role, and the simple site-binding approach is not applicable.
Additional complications arise in multi-phase systems, because in general an electrostatic potential---the so-called Donnan potential---emerges between coexisting phases.\cite{donnanTheorieMembrangleichgewichteUnd1911}
This ``Donnan effect'' leads to a pH gradient between phases that couples to the ionization state of the weak polyelectrolytes, further complicating the theoretical description.\cite{landsgesellGrandReactionMethodSimulations2020, landsgesellPHDependentSwellingWeak2022, kosovanReplyCommentSimulations2023, beyerExplainingGiantApparent2023,daiUnlockingElectrochemicalFunctions2024, ausserwogerBiomolecularCondensatesSustain2026, wengMolecularOriginsPH2026}

To model weak polyelectrolyte systems at a finite polymer concentration, various theories at different levels of detail have been developed.
At the most basic level of description are simple thermodynamic theories of homogeneous bulk solutions \cite{adame-aranaLiquidPhaseSeparation2020, majeeChargeSymmetryBroken2020, knoerdelTransferMatrixModel2021, zhengPhaseSeparationPolyelectrolytes2021, celoraDiffusiveDynamicsElectrochemical2025} 
and Poisson--Boltzmann models with additional charge-regulation terms.\cite{ninhamElectrostaticPotentialSurfaces1971, zhulinaPoissonBoltzmannTheory2011,zhengChargeRegulationPolyelectrolyte2023} 
These models are inexpensive to solve but neglect
chain connectivity.
More sophisticated theories that model chain conformations at various levels of approximation also exist, including the Scheutjens--Fleer self-consistent field theory (SF-SCFT),\cite{scheutjensStatisticalTheoryAdsorption1979,fleerPolymersInterfaces1998,israelsTheoryGraftedWeak1994} single-chain-in-mean-field simulations,\cite{leonforteSinglechaininmeanfieldSimulationsWeak2016} the molecular theory introduced by Szleifer and co-workers,\cite{napWeakPolyelectrolytesTethered2006,gongPhaseBehaviorCharge2007}
the thermodynamic theory introduced by Balzer and Wang,\cite{balzerElectroresponseWeakPolyelectrolyte2023} 
and field-theoretic treatments based on the random phase approximation.\cite{raphaelAnnealedQuenchedPolyelectrolytes1990, borukhovRandomPolyelectrolytesPolyampholytes1998, borukhovPolyelectrolyteTitrationTheory2000, ghasemiRoleElectrostaticInteractions2021}
Two of the most advanced frameworks currently available for treating multi-chain weak polyelectrolyte systems are the Ising density functional theory (iDFT) introduced by Gallegos et al. \cite{gallegosIsingDensityFunctional2021,gallegosSinglechainSimulationIsing2023,gallegosIsingDensityFunctional2026} and the grand-reaction method (G-RxMC) introduced by Landsgesell et al. \cite{landsgesellGrandReactionMethodSimulations2020, curkAcceleratedSimulationMethod2022,beyerGeneralizedGrandreactionMethod2023}
G-RxMC is a particle-based Monte Carlo method that is free of approximations for a given model but computationally demanding.
In contrast, iDFT relies on analytical approximations and is much more efficient, especially when the symmetry of a system reduces the number
of spatial dimensions.\cite{gallegosIsingDensityFunctional2026}

Although iDFT is a powerful tool, its complex formalism is difficult to appreciate for non-specialists. 
A theory of weak polyelectrolytes that is derived from a particle-based model, accounts for electrostatic fluctuations and chain conformations, and results in physically transparent expressions for charge regulation at finite polymer concentration is still missing.
In this work, we derive a theory for weak polyelectrolyte systems at a finite concentration that captures the influence of the polyelectrolyte effect and the Donnan effect on charge regulation, even in inhomogeneous systems.
The approach presented here is grounded in polymer field theory and relies on the Gibbs-Bogoliubov-Feynman variational principle\cite{feynman98a,wangFluctuationElectrolyteSolutions2010a,wangVariationalMethodsStatistical2017,shenElectrostaticCorrelationsPolyelectrolyte2017} to approximately account for electrostatic fluctuations.
Our theory generalizes the renormalized Gaussian fluctuation theory (RGFT), which was originally developed for electrolyte solutions by Wang\cite{wangFluctuationElectrolyteSolutions2010a} and later extended to polyelectrolyte solutions,\cite{shenElectrostaticCorrelationsPolyelectrolyte2017, shenPolyelectrolyteChainStructure2018} dipolar fluids,\cite{zhuangStatisticalFieldTheory2018a} and inhomogeneous systems like electrolyte interfaces\cite{agrawalSelfConsistentDescriptionVaporLiquid2022,agrawalElectrostaticCorrelationInduced2022,agrawalIonCorrelationdrivenLikecharge2023,agrawalNatureOverchargingCharge2023,agrawalUnderstandingLongrangeOpposite2024} and polyelectrolyte brushes.\cite{duanElectrostaticCorrelationAugmented2025}
To arrive at tractable equations for a homogeneous bulk solution, we combine the self-consistent equations of the RGFT for weak polyelectrolytes with our recently developed variational theory for single weak polyelectrolyte chains,\cite{beyerSequenceSpecificTheoryChargeRegulating2026} which is based on the Edwards--Singh variational principle.\cite{edwardsSizePolymerMolecule1979, doi1988theory}
The resulting bulk theory results in a transparent expression for the effective $\mathrm{p}K_{\mathrm{a}}$ value.
Whereas previous work distinguished only between the Donnan effect and a collective polyelectrolyte effect, this expression further resolves the latter into an ionic-atmosphere contribution and an intrachain contribution, which have opposite signs.
Because the framework developed here is physically transparent, inexpensive to evaluate, and straightforward to generalize to more complex systems like intrinsically disordered proteins, we expect it to be of broad importance for studies of pH-controlled liquid–liquid phase separation and of charge regulation in synthetic and biological macromolecules.

The remainder of this work is structured as follows.
In \autoref{sec:rgft}, we introduce a particle-based model of a weak polyelectrolyte solution under dialysis, express the fugacities of all ionization states in terms of the reservoir pH and the monomer $\mathrm{p}K_{\mathrm{a}}$, and transform the resulting grand-canonical partition function into a field theory.
Applying the Gibbs--Bogoliubov--Feynman variational principle with a Gaussian reference action, we then derive the self-consistent equations of the RGFT for weak polyelectrolytes.
In \autoref{sec:bulk}, we specialize these equations to a homogeneous bulk solution and show how the small-ion fugacities are calibrated to a prescribed reservoir composition.
We also show how the renormalized single-chain problem is solved approximately using the Edwards--Singh variational method.
In \autoref{sec:results}, we first derive an analytical decomposition of the effective $\mathrm{p}K_{\mathrm{a}}$ into four contributions: the Donnan potential, the Born self-energy of ionized monomers, the correlation contribution to their self-energy, and screened intrachain interactions.
We then use numerical solutions of the theory to show how these contributions determine titration curves and chain size as functions of salt concentration and pH.
In \autoref{sec:conclusion}, we summarize our findings and give an outlook on possible extensions to more complex macromolecules like intrinsically disordered proteins.
The detailed derivation of the single-chain variational equations is given in \cref{sec:si_edwards_singh}.

\section{Renormalized Gaussian Fluctuation Theory for Weak Polyelectrolytes}
\label{sec:rgft}

In this section, we derive the self-consistent equations of the RGFT for weak polyelectrolytes in three steps.
We first introduce a particle-based model of a weak polyelectrolyte solution (\autoref{sec:micro}).
Because acid–base reactions interconvert the ionization states of the chains,
the fugacities of these states are coupled. 
Therefore, in \autoref{sec:electrochemical_potentials}, we express all polyelectrolyte fugacities in terms of the pH value, the monomer $\mathrm{p}K_{\mathrm{a}}$ value, and a single polymer fugacity, resulting in a simple expression for the grand-canonical partition function.
Finally, in \autoref{sec:field-theor_repr}, we transform the particle-based representation of the grand-canonical partition function into a field theory and carry out the variational calculations using a Gaussian reference action, resulting in the self-consistent equations of our theory.

\subsection{Microscopic Model}
\label{sec:micro}
We consider a coarse-grained model of an aqueous solution of small ion species $i\in\mathcal{I}\equiv\left\{\ce{Na+},\ce{Cl-},\ce{H+},\ce{OH-}\right\}$ and weak polyelectrolyte chains.
Each small ion is represented by a single bead, and the polymer chains are represented using a bead-spring model with one bead per monomer.
Because the solvent is modeled implicitly, the autoionization of water is represented by a ``virtual'' chemical reaction,\cite{landsgesellGrandReactionMethodSimulations2020}
\begin{align}
    \emptyset\ce{ <=> H+ + OH-},
    \label{eq:ionic_product}
\end{align}
where $\emptyset$ denotes the empty set.
The equilibrium constant of this reaction is given by the ionic product of water, $K_{\mathrm{w}}=10^{-14}$.\cite{goldbook}

The framework developed in the following applies to weak polyacids, weak polybases, and, with further modifications, even weak polyampholytes and intrinsically disordered proteins.
For notational simplicity, we consider weak polyacids with $N$ chemically identical monomers per chain, each of which is either neutral ($\ce{HA}$) or ionized ($\ce{A-}$).
The two different states of the monomers are interconverted by the acid-base reaction 
\begin{align}
    \ce{HA <=> A- + H+}.
    \label{eq:acid_base_equilibrium}
\end{align}
Because each monomer can exist in two ionization states, a chain can exist in $2^N$ distinct ionization states.
We label them by $\boldsymbol{\alpha}\equiv (\alpha_1,\alpha_2,...,\alpha_N)$, where $\alpha_j\in\left\{0,1\right\}$ is the instantaneous degree of ionization of monomer $j$.
For weakly acidic monomers, $\alpha_j=0$ in the neutral state and $\alpha_j=1$ in the ionized state.
The degree of ionization of a weak polyacid molecule in state $\boldsymbol{\alpha}$ is
\begin{align}
    \alpha \equiv \frac{1}{N}\sum_{j=1}^N \alpha_j.
\end{align}
In the following, we use the notation $\boldsymbol{\alpha}$ both for the $N$-tuple $(\alpha_1,\alpha_2,...,\alpha_N)$ of monomer ionization states and as the label of the corresponding polyacid species in this ionization state.
Furthermore, in this subsection, we treat the different ionization states $\boldsymbol{\alpha}$ as distinct chemical species.
Because acid–base reactions interconvert these species, their chemical potentials are coupled, as we will establish in \autoref{sec:electrochemical_potentials}.

Our coarse-grained model includes three types of interactions: (1) bonded interactions within chains, (2) excluded volume interactions, and (3) electrostatic interactions.
Bonded interactions are described by the Hamiltonian $H_{\mathrm{B}}$, which is a sum of single-chain bond Hamiltonians. 
The derivation presented in the following holds for any functional form of $H_{\mathrm{B}}$, which, therefore, does not have to be specified at this point; in \autoref{sec:edwards_singh} we use harmonic bonds.

Excluded volume interactions are modeled through a $\delta$-interaction,\cite{edwardsStatisticalMechanicsPolymers1965,doi1988theory}
\begin{align}
    v^{\mathrm{ex}}(\mathbf{r}) = v\delta(\mathbf{r}).
    \label{eq:delta_interaction}
\end{align}
We use reduced units in which $\beta\equiv 1/k_{\mathrm{B}}T = 1$, so that the parameter $v$ has the dimension of a volume.
Similar to generic bead-spring models commonly used in simulations of weak polyelectrolytes,\cite{landsgesellSimulationsIonizationEquilibria2019} we use the same value of $v$ for all pairs of species.
The instantaneous density of the system is
\begin{equation}
\hat\rho(\mathbf{r})=\sum_{i\in\mathcal I}\sum_{A=1}^{n_i}\delta(\mathbf{r}-\mathbf{r}_{i A})+\sum_{\boldsymbol{\alpha}}\sum_{A=1}^{n_{\boldsymbol{\alpha}}}\sum_{j=1}^{N}\delta(\mathbf{r}-\mathbf{R}_{\boldsymbol{\alpha} Aj}).
\label{eq:smeared_mass_density}
\end{equation}
Here, $\mathbf{r}_{iA}$ is the position of the $A^{\mathrm{th}}$ particle of ion species $i$, and $\mathbf{R}_{\boldsymbol{\alpha} Aj}$ is the position of the $j^{\mathrm{th}}$ monomer of the $A^{\mathrm{th}}$ molecule of weak polyelectrolyte species $\boldsymbol{\alpha}$.
The symbols $n_i$ and $n_{\boldsymbol{\alpha}}$ denote the number of molecules of ion species $i$ and weak polyelectrolyte species $\boldsymbol{\alpha}$, respectively.
Using \cref{eq:smeared_mass_density}, the excluded volume energy reads
\begin{equation}
H_{\mathrm{ex}}=\frac12\int\mathrm{d}\mathbf{r}\,\mathrm{d}\mathbf{r}'\,\hat\rho(\mathbf{r})\,v^{\mathrm{ex}}(\mathbf{r}-\mathbf{r}')\,\hat\rho\left(\mathbf{r}'\right).
\end{equation}
This expression contains a divergent excluded volume self-energy of the form $v\delta (0)/2$ for each bead (ions and monomers).
Because we treat excluded volume interactions at the mean-field level, the divergence is absorbed into the one-body free energy $f_i$ of each species (see \autoref{sec:electrochemical_potentials}).

Electrostatic interactions are described in an implicit solvent framework, where dielectric effects are encoded in the dielectric permittivity $\varepsilon(\mathbf{r})$.
We introduce a scaled permittivity $\epsilon \equiv \varepsilon / \beta e^2$; $e$ is the elementary charge.
The electrostatic interaction between two unit point charges at positions $\mathbf{r}$ and $\mathbf{r}'$ is the Coulomb operator $C$, the solution of Poisson's equation for a point charge:
\begin{equation}
-\nabla\cdot\bigl[\epsilon\,\nabla C\left(\mathbf{r},\mathbf{r}'\right)\bigr]=\delta(\mathbf{r}-\mathbf{r}').
\label{eq:Coulomb}
\end{equation}
Because we treat electrostatic interactions beyond the mean-field approximation, the electrostatic self-energies must remain finite.
To regularize the electrostatic self-energies, we smear out the charge distributions of small ions and charged monomers using Gaussian functions,\cite{wangFluctuationElectrolyteSolutions2010a}
\begin{equation}
h_i(\mathbf{r})=\left(\frac{1}{2b_i^2}\right)^{3/2}\exp\left(-\frac{\pi r^2}{2b_i^2}\right),
\label{eq:gaussian_smearing_function}
\end{equation}
where $b_i$ is the Born radius of species $i$ (denoted $a_i$ in refs~\citenum{wangFluctuationElectrolyteSolutions2010a,zhuangStatisticalFieldTheory2018a,shenElectrostaticCorrelationsPolyelectrolyte2017, shenPolyelectrolyteChainStructure2018}).
In the following, we assume the smearing function of charged monomers to be independent of the position of a monomer along the polyelectrolyte backbone.
The instantaneous charge density of the system is then given by 
\begin{equation}
\hat\rho^{\mathrm{chg}}(\mathbf{r})=\sum_{i\in\mathcal I}z_i\sum_{A=1}^{n_i}h_i(\mathbf{r}-\mathbf{r}_{i A})-\sum_{\boldsymbol{\alpha}}\sum_{A=1}^{n_{\boldsymbol{\alpha}}}\sum_{j=1}^{N}\alpha_j\,h_{\mathrm{p}}(\mathbf{r}-\mathbf{R}_{\boldsymbol{\alpha} Aj}),
\end{equation}
where $z_i$ is the signed valence of ion species $i$.
In terms of the instantaneous charge density, the Coulomb energy reads
\begin{equation}
H_{\mathrm{C}}=\frac12\int\mathrm{d}\mathbf{r}\,\mathrm{d}\mathbf{r}'\,\hat\rho^{\mathrm{chg}}(\mathbf{r})\,C(\mathbf{r},\mathbf{r}')\,\hat\rho^{\mathrm{chg}}(\mathbf{r}').
\end{equation}
Because of the smearing, $H_{\mathrm{C}}$ contains the finite electrostatic self-energies of small ions and polyelectrolyte chains. 
For a constant permittivity $\epsilon$, we have $C\left(\mathbf{r},\mathbf{r}'\right)=1/\left(4\pi\epsilon \left|\mathbf{r}-\mathbf{r}'\right|\right)$ and the bare self-energies of small ions are given by the Born self-energy\cite{wangFluctuationElectrolyteSolutions2010a}
\begin{align}
u_i^{\mathrm{B}}=\frac{z_i^2}{2}\,h_i*C*h_i=\frac{z_i^2}{8\pi\epsilon b_i},
\label{eq:born_energy}
\end{align}
where the symbol $*$ denotes a convolution.

\begin{figure*}[tb]
\centering
\includegraphics[width=\columnwidth]{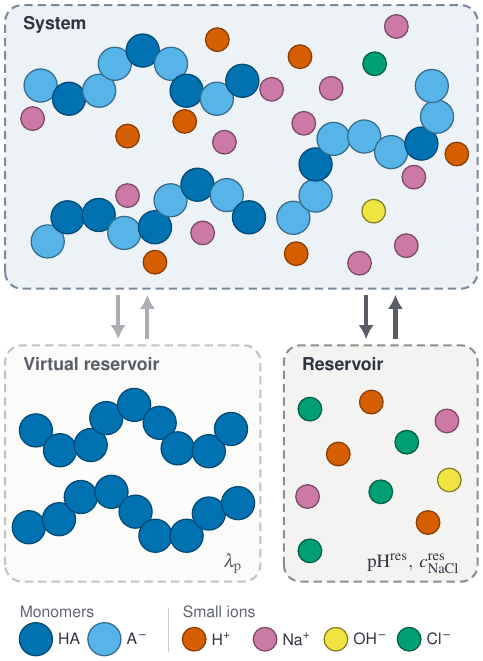}
\caption{\label{fig:schematic} 
Schematic representation of a weak polyelectrolyte solution undergoing dialysis: the ``system'' phase contains weak polyelectrolyte chains and can exchange small ions ($\ce{Na+},\ce{Cl-},\ce{H+},\ce{OH-}$) with the ``reservoir'' through a semipermeable membrane.
The reservoir is maintained at a fixed pH value ($\mathrm{pH}^{\mathrm{res}}$) and concentration of monovalent salt ($c_{\ce{NaCl}}^{\mathrm{res}}$). 
The overall concentration of polymers in the system, irrespective of their ionization state, is fixed. 
In the theoretical description, the polymer concentration in the system is set by the fugacity $\lambda_{\mathrm{p}}$ of a second, ``virtual'' reservoir.
}
\end{figure*}

\subsection{Grand Canonical Ensemble, Reference States, and Fugacities of Ionization States}
\label{sec:electrochemical_potentials} 
We study a weak polyelectrolyte solution undergoing dialysis (\cref{fig:schematic}).
In this two-phase setup, a weak polyelectrolyte solution is coupled to a reservoir at a well-defined pH value ($\mathrm{pH}^{\mathrm{res}}$) and salt concentration ($c_{\mathrm{NaCl}}^{\mathrm{res}}$).
As in experiments, we assume that $\mathrm{pH}^{\mathrm{res}}$ is adjusted by adding a strong acid ($\ce{HCl}$) to the reservoir to lower $\mathrm{pH}^{\mathrm{res}}$, or a strong base ($\ce{NaOH}$) to raise $\mathrm{pH}^{\mathrm{res}}$.
The system and the reservoir are separated by a membrane that is permeable to small ions but not to polymer chains. 
Small ions are therefore exchanged
between the two phases, resulting in an electrochemical equilibrium, whereas the total number of chains in the system is fixed.
In addition to these grand-canonical exchanges, the $2^N$ different ionization states of the weak polyelectrolytes are interconverted by acid-base reactions.

In particle-based simulations, the described setup is most conveniently modeled in the semi-grand canonical ensemble, called the ``grand-reaction ensemble'' by Landsgesell et al.\cite{landsgesellGrandReactionMethodSimulations2020}
For the field-theoretic treatment developed in this work, we also let the total number of chains fluctuate using the grand-canonical ensemble; the chain fugacity of neutral chains is then chosen to give the desired polymer concentration.
In this grand-canonical description, the system is coupled to two separate reservoirs (see \cref{fig:schematic}): (1) a solution of small ions, corresponding to the physical reservoir of the dialysis setup, and (2) a ``virtual'' reservoir of polymer chains, which sets the overall polyelectrolyte concentration in the system.
The grand-canonical partition function of the system then reads
\begin{widetext}
\begin{align}
\Xi=\prod_{i\in\mathcal{I}}\sum_{n_i}\frac{\lambda_i^{n_i}}{n_i!}\;\prod_{\boldsymbol{\alpha}}\sum_{n_{\boldsymbol{\alpha}}}\frac{\lambda_{\boldsymbol{\alpha}}^{n_{\boldsymbol{\alpha}}}}{n_{\boldsymbol{\alpha}}!}\int\prod_{i,A}\mathrm{d}\mathbf{r}_{iA}\int\prod_{\boldsymbol{\alpha},A}\mathcal D\mathcal{R}_{\boldsymbol{\alpha} A}\;e^{-H_{\mathrm{B}}-H_{\mathrm{ex}}-H_{\mathrm{C}}}.
\label{eq:partition_function_initial}
\end{align}
\end{widetext}
Here, $\lambda_i$ is the fugacity of species $i$ and $\int\mathcal D\mathcal{R}_{\boldsymbol{\alpha} A}$ denotes the integration over all conformations of the $A^{\mathrm{th}}$ chain of species $\boldsymbol{\alpha}$.
Below, we express the fugacities of all $2^N$ ionization states in terms of the fugacity of neutral chains $\lambda_{\mathrm{p}}$, and a weight that depends on $\mathrm{pH}^{\mathrm{res}}$ and $\mathrm{p}K_{\mathrm{a}}$.

The fugacities of ions and polymer chains are respectively given by
\begin{align}
    \lambda_i &\equiv \frac{e^{\mu_i-f_i}}{\mathcal V_i},\label{eq:definition_fugacity}\\
    \lambda_{\boldsymbol{\alpha}} &\equiv \frac{e^{\mu_{\boldsymbol{\alpha}}-f_{\boldsymbol{\alpha}}}}{\mathcal V_\mathrm{p}^N}.
\end{align}
In the above equations, $\mu_i$ is the electrochemical potential of species $i$, $\mathcal V_i$ is the corresponding bead volume, and $\mathcal V_\mathrm{p}$ is the volume of a monomer, which we take to be the same for both ionization states and for isolated beads and monomers that are part of a chain, $\mathcal V_{\ce{HA}}=\mathcal V_{\ce{A-}}=\mathcal V_\mathrm{p}$.
The symbol $f_i$ denotes the one-body free energy of species $i$, which accounts for effects not included in our coarse-grained description, such as internal degrees of freedom of the coarse-grained beads \cite{mcmillanStatisticalThermodynamicsMulticomponent1945,vafaeiMcMillanMayerTheorySolutions2014}.
Because only the combination $e^{-f_i}/\mathcal V_i$ enters the fugacities, any difference in bead volumes could in principle also be absorbed into the one-body free energies.
As we will show in the following, the one-body free energies determine the bare equilibrium constant of the acidic monomers. 

We adopt an assumption common in coarse-grained models of weak polyelectrolytes: a monomer has the same bare equilibrium constant whether it is an isolated bead or part of a chain.
This assumption is equivalent to assuming that charged monomers have the same Born radius whether they are isolated or part of a chain, and that the one-body free energy of the ionization state $\boldsymbol{\alpha}$ is a sum of single-bead contributions:
\begin{align}
    f_{\boldsymbol{\alpha}} = \sum_{j=1}^{N} f_{j,\alpha_j} = N\left[f_{\ce{HA}} + \alpha\left(f_{\ce{A-}}-f_{\ce{HA}}\right)\right].
    \label{eq:definition_f_polymer}
\end{align}
Here, $f_{\ce{HA}}$ and $f_{\ce{A-}}$ are the one-body free energies of isolated, single $\ce{HA}$ and $\ce{A-}$ beads, respectively.

To connect our model to measured $\mathrm{pH}$ and $\mathrm{p}K_{\mathrm{a}}$ values, which are defined with respect to a standard concentration,\cite{ewingStandardQuantitiesChemical1994} we express all electrochemical potentials with respect to a reference state. 
In this fictitious state of homogeneous number density $\rho^{\ominus}$ and permittivity $\epsilon^\ominus$, solutes do not
interact with each other.\cite{atkinsphysical}
For a dilute system, the density of ion species $i$ or isolated beads $\ce{HA}$, $\ce{A-}$ is given by 
\begin{align}
    \rho_i = \frac{e^{\mu_i-f_i-u_i^{\ominus}}}{\mathcal V_i}.
    \label{eq:rho_dilute}
\end{align}
In this equation, we have taken into account the Born energy of the bead (\cref{eq:born_energy}) for a permittivity $\epsilon^{\ominus}$, $u_i^\ominus = z_i^2/8\pi\epsilon^{\ominus}b_i$; all other solute-solute interactions vanish in the dilute limit.
For polyelectrolyte chains, \cref{eq:rho_dilute} does not hold; $u_i^{\ominus}$ is then replaced by a term that contains the single-chain partition function.\cite{shenElectrostaticCorrelationsPolyelectrolyte2017}
Using \cref{eq:rho_dilute}, the electrochemical potential of ion species $i$ reads
\begin{align}
    \mu_i = \ln\left(\rho_i \mathcal V_i\right) + f_i + u_i^{\ominus}
\end{align}
and in the fictitious reference state it becomes 
\begin{align}
    \mu_i^\ominus = \ln\left(\rho^\ominus \mathcal V_i\right) + f_i + u_i^{\ominus}.
\label{eq:reference_chemical_potential}
\end{align}
At arbitrary density, we decompose the electrochemical potential into a reference term, an ideal term, and an excess term,
\begin{align}
    \mu_i = \mu_i^\ominus + \ln\left(\frac{c_i}{c^\ominus}\right) + \mu_i^{\mathrm{ex}} = \mu_i^\ominus + \mu_i^{\mathrm{id}} + \mu_i^{\mathrm{ex}},
    \label{eq:chemical_potential_solution}
\end{align}
where $c^\ominus$ is the molar concentration corresponding to the reference number density $\rho^{\ominus}$. 
Number densities and molar concentrations are related by $\rho_i=N_{\mathrm{A}}c_i=\rho^{\ominus}c_i/c^{\ominus}$, where $N_{\mathrm{A}}$ is the Avogadro constant.
In the following, we set $c^\ominus=1\,\mathrm{M}$, which is the convention used in the IUPAC definition of the pH and for $\mathrm{p}K_{\mathrm{a}}$ values of weak acids and bases \cite{ewingStandardQuantitiesChemical1994}.
Note that the excess electrochemical potential as defined in \cref{eq:chemical_potential_solution} contains neither the one-body free energy $f_i$ nor the self-energy $u_i^{\ominus}$.

The relative activity of species $i$ is defined as 
\begin{align}
    a_i \equiv e^{\mu_i-\mu_i^\ominus} = \frac{\lambda_i}{\rho^{\ominus}}e^{-u_i^\ominus}.
    \label{eq:definition_activity}
\end{align}
For $\ce{H+}$ ions, the relative activity is directly related to the pH value in the reservoir:\cite{landsgesellGrandReactionMethodSimulations2020,kosovanReplyCommentSimulations2023}
\begin{align}
    \mathrm{pH}^{\mathrm{res}} = -\log_{10}a_{\ce{H+}}.
    \label{eq:definition_pH}
\end{align}
The activities of all small ion species are ultimately determined by the reservoir composition ($\mathrm{pH}^{\mathrm{res}}$ and $c_{\mathrm{NaCl}}^{\mathrm{res}}$) \cite{landsgesellGrandReactionMethodSimulations2020}.
Because the mapping $\left(\mathrm{pH}^{\mathrm{res}},c_{\mathrm{NaCl}}^{\mathrm{res}}\right)\mapsto\left(a_{\ce{H+}},a_{\ce{OH-}},a_{\ce{Na+}},a_{\ce{Cl-}}\right)$ requires solving the theory for the polymer-free reservoir, we establish it in \autoref{sec:calibrating}. 
Using the activities, we write the law of mass action for the acid-base equilibrium given in \cref{eq:acid_base_equilibrium}, assuming that we have isolated beads $\ce{HA}$, $\ce{A-}$ that are not part of a chain:
\begin{align}
    \frac{a_{\ce{A-}}a_{\ce{H+}}}{a_{\ce{HA}}} = K_{\mathrm{a}}.
\end{align}
Here,
\begin{align}
    10^{-\mathrm{p}K_{\mathrm{a}}} = K_{\mathrm{a}} \equiv \exp\left(\mu_{\ce{HA}}^{\ominus}-\mu_{\ce{A-}}^{\ominus}-\mu_{\ce{H+}}^{\ominus}\right)
    \label{eq:definition_pK}
\end{align}
is the monomer equilibrium constant.

The fugacities of the different ionization states of the polyacids are not independent, but coupled by the law of mass action for the acid-base equilibria. 
To find an expression for the electrochemical potentials $\mu_{\boldsymbol{\alpha}}$, we follow our earlier work \cite{beyerGeneralizedGrandreactionMethod2023} and link the $2^N-1$
ionization states carrying a charge to the neutral state.
Any ionization state $\boldsymbol{\alpha}$ of the weak polyelectrolyte is related to the neutral state $\boldsymbol{\alpha}_0$ via the following acid-base equilibrium:
\begin{align}
    \ce{\boldsymbol{\alpha}_0 <=> \boldsymbol{\alpha} +\alpha\emph{N}\, H+}.
    \label{eq:equilibrium_alpha}
\end{align}
The chemical equilibrium condition for this reaction reads
\begin{align}
    \mu_{\boldsymbol{\alpha}} = \mu_{\mathrm{p}} - \alpha N\mu_{\ce{H+}},
    \label{eq:chemical_potential_polymer}
\end{align}
where $\mu_{\mathrm{p}}\equiv \mu_{\boldsymbol{\alpha}_0}$ is the electrochemical potential of the neutral state.
Using \cref{eq:definition_f_polymer} and \cref{eq:chemical_potential_polymer}, we rewrite the fugacities of the different ionization states as follows:
\begin{align}
    \lambda_{\boldsymbol{\alpha}} = \frac{e^{\mu_{\boldsymbol{\alpha}}-f_{\boldsymbol{\alpha}}}}{\mathcal V_\mathrm{p}^N} = \underbrace{\frac{e^{\mu_{\mathrm{p}}-Nf_{\ce{HA}}}}{\mathcal V_\mathrm{p}^N}}_{\equiv \lambda_{\mathrm{p}}}\times\underbrace{\left(e^{-\mu_{\ce{H+}}-f_{\ce{A-}}+f_{\ce{HA}}}\right)^{\alpha N}}_{\equiv g^{\alpha N}}.
    \label{eq:fugacity_alpha}
\end{align}
Here, $\lambda_{\mathrm{p}}$ is the fugacity of the weak polyelectrolyte in the neutral state; this parameter is set by the virtual reservoir and determines the overall polyelectrolyte concentration in the system.
The weight $g$ is expressed in terms of the reservoir composition using the definition of the chemical equilibrium constant (\cref{eq:definition_pK}) and the reservoir pH (\cref{eq:definition_pH}):
\begin{align}
\begin{split}
    g =& e^{-\mu_{\ce{H+}}-f_{\ce{A-}}+f_{\ce{HA}}}= e^{-\mu_{\ce{H+}} + \mu_{\ce{H+}}^\ominus}\times e^{-\mu_{\ce{H+}}^\ominus - \mu_{\ce{A-}}^\ominus + \mu_{\ce{HA}}^\ominus}\times e^{u_{\ce{A-}}^{\ominus}}\\
    =& 10^{\mathrm{pH}^{\mathrm{res}}-\mathrm{p}K_{\mathrm{a}}}e^{u_{\ce{A-}}^{\ominus}}.
\end{split}
\end{align}
Using \cref{eq:partition_function_initial,eq:fugacity_alpha}, the grand-canonical partition function of the system reads
\begin{widetext}
\begin{align}
\begin{split}
\Xi=\prod_{i\in\mathcal{I}}\sum_{n_i}\frac{\lambda_i^{n_i}}{n_i!}\;\prod_{\boldsymbol{\alpha}}\sum_{n_{\boldsymbol{\alpha}}}\frac{\left(\lambda_{\mathrm{p}} g^{\alpha N}\right)^{n_{\boldsymbol{\alpha}}}}{n_{\boldsymbol{\alpha}}!}\int\prod_{i,A}\mathrm{d}\mathbf{r}_{iA}\int\prod_{\boldsymbol{\alpha},A}\mathcal D\mathcal{R}_{\boldsymbol{\alpha} A}\;e^{-H_{\mathrm{B}}-H_{\mathrm{ex}}-H_{\mathrm{C}}}.
\end{split}
\label{eq:grand-canoncial_partition_function_particles}
\end{align}
\end{widetext}

\subsection{Field-Theoretic Representation and Variational Calculation}
\label{sec:field-theor_repr}
We now transform the particle-based partition function into an exact field-theoretic representation using a Hubbard–Stratonovich transformation, which
decouples both the excluded-volume and the electrostatic interactions.\cite{fredricksonEquilibriumTheoryInhomogeneous2005, fredricksonFieldTheoreticSimulationsSoft2023,shenElectrostaticCorrelationsPolyelectrolyte2017}
The grand-canonical partition function (\cref{eq:grand-canoncial_partition_function_particles}) then becomes a functional integral over a fluctuating chemical potential field $\omega$ and a fluctuating electrostatic potential $\Psi$:
\begin{align}
\Xi=\frac{1}{\mathcal{N}}\int\mathcal D\omega\,\mathcal D\Psi\;e^{-L[\omega,\Psi]}.
\label{eq:partition_function_field_theory_exact}
\end{align}
Here, $\mathcal{N}$ is a normalization constant, and the effective action reads
\begin{widetext}
\begin{align}
\begin{split}
L[\omega,\Psi]=&\frac12\int\mathrm{d}\mathbf{r}\,\mathrm{d}\mathbf{r}'\,\Psi(\mathbf{r})\,C^{-1}\left(\mathbf{r},\mathbf{r}'\right)\Psi\left(\mathbf{r}'\right)+ \frac{1}{2v}\int\mathrm{d}\mathbf{r}\,\omega(\mathbf{r})^2-\sum_{i\in\mathcal I}\lambda_i \mathcal{Q}_i-\lambda_{\mathrm{p}}\mathcal{Q}_{\mathrm{p}},
\end{split}
\end{align}
where $C^{-1}$ is the functional inverse of the Coulomb operator (\cref{eq:Coulomb}).
The single-molecule partition functions of small ions and weak polyelectrolytes are respectively given by 
\begin{align}
\mathcal{Q}_i[\omega,\Psi]&=\int\mathrm{d}\mathbf{r}\,\exp\left[-i \omega -iz_ih_i * \Psi\right],\\
\mathcal{Q}_{\mathrm{p}}[\omega,\Psi]&=\sum_{\boldsymbol{\alpha}}g^{\alpha N}\int\mathcal D\mathcal R\,\exp\left[-H_{\mathrm{B}1}-i \int\mathrm{d}\mathbf{r}\,\omega\,\hat\rho_{\mathrm{p}1}-i\int\mathrm{d}\mathbf{r}\,\Psi\,\hat\rho^{\mathrm{chg}}_{\boldsymbol{\alpha}1}\right]. 
\label{eq:single_chain_partition_function}
\end{align}
\end{widetext}
In \cref{eq:single_chain_partition_function}, the symbols $H_{\mathrm{B}1}$, $\hat\rho_{\mathrm{p}1}$ and $\hat\rho^{\mathrm{chg}}_{\boldsymbol{\alpha}1}$ denote the single-chain bond Hamiltonian, the instantaneous single-chain monomer density, and the instantaneous single-chain charge density, respectively. 
The symbol $\int\mathcal D\mathcal R$ is a shorthand notation for the integration over all conformations of the single chain.
Apart from the single-chain partition function $\mathcal Q_{\mathrm{p}}$, the field-theoretic representation derived here is identical to field theories previously derived for strong polyelectrolytes;\cite{fredricksonFieldTheoreticSimulationsSoft2023} $\mathcal{Q}_{\mathrm{p}}$ for weak polyelectrolytes contains not only an integral over chain conformations but also a weighted sum over all ionization states $\boldsymbol{\alpha}$.

\Cref{eq:partition_function_field_theory_exact} is an exact field-theoretic representation of the particle-based model and cannot be evaluated in closed form.
Following Shen and Wang,\cite{shenElectrostaticCorrelationsPolyelectrolyte2017} we therefore approximate the functional integrals over the fluctuating fields $\omega$ and $\Psi$.
We use the saddle-point approximation for the field $W\equiv i\omega$, resulting in a mean-field theory for excluded volume interactions.
Applying the same approximation to the fluctuating electrostatic potential $\Psi$ would result in an electrostatic mean-field theory of Poisson--Boltzmann type, as in SF-SCFT for weak polyelectrolytes.\cite{scheutjensStatisticalTheoryAdsorption1979,fleerPolymersInterfaces1998,israelsTheoryGraftedWeak1994}
For a homogeneous bulk solution, this electrostatic mean-field theory reduces to the Donnan theory coupled to the Henderson--Hasselbalch equation.\cite{donnanTheorieMembrangleichgewichteUnd1911,landsgesellGrandReactionMethodSimulations2020, beyerExplainingGiantApparent2023} 
It therefore accounts neither for electrostatic fluctuations nor for the effects of electrostatic interactions on polyelectrolyte chain structure.
To capture these effects, we invoke the Gibbs-Bogoliubov-Feynman variational 
principle.\cite{feynman98a,wangFluctuationElectrolyteSolutions2010a,wangVariationalMethodsStatistical2017,shenElectrostaticCorrelationsPolyelectrolyte2017}

In the variational approach, the grand potential is approximated by the variational grand potential,
\begin{align}
\Omega_{\mathrm{var}} \equiv \Omega_{\mathrm{ref}} + \left\langle L-L_{\mathrm{ref}}\right\rangle_{\mathrm{ref}},
\end{align}
which is required to be stationary with respect to the variational parameters of the reference action $L_{\mathrm{ref}}$.\cite{feynman98a,wangFluctuationElectrolyteSolutions2010a,wangVariationalMethodsStatistical2017,shenElectrostaticCorrelationsPolyelectrolyte2017}
Here, $\Omega_{\mathrm{ref}}$ is the grand potential of the reference system and $\left\langle ...\right\rangle_{\mathrm{ref}}$ denotes an average with respect to the distribution generated by the reference action.
The remainder of this work involves averages over several distinct distributions, generated by the exact action $L$, the reference action $L_{\mathrm{ref}}$, a renormalized single-chain Hamiltonian, and a trial single-chain Hamiltonian (\cref{sec:edwards_singh}).
For brevity, in the following we drop the subscripts on angular brackets and rely on the context to identify the distribution in each case.
We use a Gaussian reference action,\cite{wangFluctuationElectrolyteSolutions2010a,shenElectrostaticCorrelationsPolyelectrolyte2017}
\begin{widetext}
\begin{align}
L_{\mathrm{ref}}[\Psi]=\frac12\int\mathrm{d}\mathbf{r}\,\mathrm{d}\mathbf{r}'\,\left[\Psi(\mathbf{r})+i\psi(\mathbf{r})\right]\,G^{-1}(\mathbf{r},\mathbf{r}')\,\left[\Psi(\mathbf{r}')+i\psi(\mathbf{r}')\right],
\label{eq:Lref}
\end{align}
with the mean electrostatic potential $\psi(\mathbf{r})$ and the Green's function $G(\mathbf{r},\mathbf{r}')$, which are treated as variational parameters to be optimized.
Using \cref{eq:Lref} and the saddle-point approximation for the field $W$, up to a constant, the variational grand potential reads\cite{shenElectrostaticCorrelationsPolyelectrolyte2017}
\begin{align}
\begin{split}
    \Omega_{\mathrm{var}} =& -\frac{1}{2}\ln\left(\mathrm{det}\, G\right) - \frac{1}{2v}\int\mathrm{d}\mathbf{r}\,W(\mathbf{r})^2 +\frac{1}{2}\int\mathrm{d}\mathbf{r}\,\mathrm{d}\mathbf{r}'\,\left[C^{-1}\left(\mathbf{r},\mathbf{r}'\right)G\left(\mathbf{r},\mathbf{r}'\right)-\psi(\mathbf{r}) C^{-1}\left(\mathbf{r},\mathbf{r}'\right)\psi\left(\mathbf{r}'\right)\right]\\
    &-\sum_{i\in\mathcal I}\lambda_i \left\langle\mathcal{Q}_i\right\rangle-\lambda_{\mathrm{p}}\left\langle\mathcal{Q}_{\mathrm{p}}\right\rangle.
\end{split}
\label{eq:variational_grand_potential}
\end{align}
\end{widetext}

The renormalized single-ion partition functions appearing in \cref{eq:variational_grand_potential} are given by\cite{shenElectrostaticCorrelationsPolyelectrolyte2017}
\begin{align}
   \left\langle \mathcal Q_{i}\right\rangle = \int\mathrm{d}\mathbf{r}\,\exp\left[-W - z_ih_i * \psi-u_i\right],
\end{align}
with the ion self-energies
\begin{align}
u_i(\mathbf{r})=\frac{z_i^2}{2}h_i * G*h_i.
\label{eq:self-energies-variational}
\end{align}
The self-energies $u_i$ differ from the Born self-energies $u_i^{\mathrm{B}}$ defined in \cref{eq:born_energy}:
whereas $u_i^{\mathrm{B}}$ are single-particle quantities, $u_i$ account self-consistently for electrostatic correlations through the variationally determined Green’s function $G$.\cite{wangFluctuationElectrolyteSolutions2010a}
The renormalized single-chain partition function of a weak polyelectrolyte chain is given by,\cite{shenElectrostaticCorrelationsPolyelectrolyte2017}
\begin{widetext}
\begin{align}
\left\langle \mathcal Q_{\mathrm{p}}\right\rangle=\sum_{\boldsymbol{\alpha}}g^{\alpha N}\int\mathcal D\mathcal R\,\exp\left[-H_{\mathrm{B}1}-\int\mathrm{d}\mathbf{r}\,W\hat\rho_{\mathrm{p}1}-\int\mathrm{d}\mathbf{r}\,\psi\,\hat\rho^{\mathrm{chg}}_{\boldsymbol{\alpha}1}-u_{\mathrm{p}}^{\mathrm{inst}}(\mathcal R,\boldsymbol{\alpha})\right].
\label{eq:renormalized_single_chain_partition}
\end{align}
The instantaneous polyelectrolyte self-energy,
\begin{align}
u_{\mathrm{p}}^{\mathrm{inst}}(\mathcal R,\boldsymbol{\alpha})\equiv 
\frac12\int\mathrm{d}\mathbf{r}\,\mathrm{d}\mathbf{r}'\,\hat\rho^{\mathrm{chg}}_{\boldsymbol{\alpha}1}(\mathbf{r})\,G\left(\mathbf{r},\mathbf{r}'\right)\,\hat\rho^{\mathrm{chg}}_{\boldsymbol{\alpha}1}\left(\mathbf{r}'\right),
\label{eq:instantaneous_self_energy_pe}
\end{align}
\end{widetext}
depends both on the chain conformation $\mathcal R$ and on the ionization state $\boldsymbol{\alpha}$.

The variational calculation follows that of Shen and Wang for strong polyelectrolytes;\cite{shenElectrostaticCorrelationsPolyelectrolyte2017} it differs in two respects: (1) excluded volume enters through a $\delta$-interaction rather than an incompressibility constraint, and (2) the renormalized single-chain partition function $\left\langle\mathcal Q_{\mathrm{p}}\right\rangle$ contains a sum over ionization states.  
The three stationarity conditions result in the following self-consistent equations.

The saddle-point approximation for the chemical potential field $W(\mathbf{r})$ results in an equation resembling the mean-field equations of polymeric self-consistent field theory:\cite{fredricksonFieldTheoreticSimulationsSoft2023}
\begin{align}
    \frac{W(\mathbf{r})}{v} = \sum_{i\in\mathcal I} \rho_i(\mathbf{r}) + \rho_{\mathrm{p}}(\mathbf{r}).
    \label{eq:constitutive_equation_w}
\end{align}
Here, the densities of ions are given by
\begin{align}
    \rho_i(\mathbf{r}) &= \lambda_i e^{-W-z_ih_i*\psi-u_i}.\label{eq:density_ions}
\end{align}
The monomer density is given by 
\begin{align}
    \rho_{\mathrm{p}}(\mathbf{r}) &= -\lambda_{\mathrm{p}} \frac{\delta \left\langle\mathcal{Q}_{\mathrm{p}}\right\rangle}{\delta W(\mathbf{r})}.\label{eq:density_polymer}
\end{align}

Stationarity with respect to the mean electrostatic potential results in an equation of the Poisson--Boltzmann form:\cite{shenElectrostaticCorrelationsPolyelectrolyte2017}
\begin{align}
    -\nabla\cdot\left(\epsilon(\mathbf{r})\nabla\psi(\mathbf{r})\right) = \sum_{i\in\mathcal I} \rho_i^{\mathrm{chg}}(\mathbf{r}) + \rho_{\mathrm{p}}^{\mathrm{chg}}(\mathbf{r}).
    \label{eq:constitutive_equation_potential}
\end{align}
The charge densities of the ions and of the weak polyelectrolytes are
\begin{align}
    \rho_i^{\mathrm{chg}}(\mathbf{r}) &= \lambda_iz_ih_i * e^{-W-z_ih_i*\psi-u_i},\\
    \rho_{\mathrm{p}}^{\mathrm{chg}}(\mathbf{r}) &= -\lambda_{\mathrm{p}} \frac{\delta \left\langle\mathcal{Q}_{\mathrm{p}}\right\rangle}{\delta \psi(\mathbf{r})}.
    \label{eq:charge_density_pe_general}
\end{align}
Note that in contrast to the densities (\cref{eq:density_ions,eq:density_polymer}), the charge densities are smeared out.

For the Green's function, the variational condition yields the following nonlocal equation:\cite{shenElectrostaticCorrelationsPolyelectrolyte2017}
\begin{widetext}
\begin{align}
    \delta\left(\mathbf{r}-\mathbf{r}'\right) =  \int\mathrm{d}\mathbf{r}_1\,\left[C^{-1}\left(\mathbf{r},\mathbf{r}_1\right)+2I\left(\mathbf{r},\mathbf{r}_1\right)\right]G\left(\mathbf{r}_1,\mathbf{r}'\right).
    \label{eq:constitutive_equation_g_el}
\end{align}
The generalized ionic strength $I\left(\mathbf{r},\mathbf{r}'\right)$ is defined as\cite{shenElectrostaticCorrelationsPolyelectrolyte2017} 
\begin{align}
\begin{split}
    I\left(\mathbf{r},\mathbf{r}'\right) \equiv \sum_{i\in\mathcal I}\frac{z_i^2}{2}\int\mathrm{d}\mathbf{r}_1\,h_i\left(\mathbf{r}-\mathbf{r}_1\right)\rho_i\left(\mathbf{r}_1\right)h_i\left(\mathbf{r}_1-\mathbf{r}'\right) + \frac{\lambda_{\mathrm{p}}}{2}\left\langle\mathcal{Q}_{\mathrm{p}}\right\rangle\left\langle\hat\rho^{\mathrm{chg}}_{\boldsymbol{\alpha}1}(\mathbf{r})\hat\rho^{\mathrm{chg}}_{\boldsymbol{\alpha}1}\left(\mathbf{r}'\right)\right\rangle,
    \label{eq:constitutive_equation_ionic_strength}
\end{split}
\end{align}
\end{widetext}
with the single-chain charge-charge correlation function:\cite{shenElectrostaticCorrelationsPolyelectrolyte2017}
\begin{align}
    \left\langle\hat\rho^{\mathrm{chg}}_{\boldsymbol{\alpha}1}(\mathbf{r})\hat\rho^{\mathrm{chg}}_{\boldsymbol{\alpha}1}\left(\mathbf{r}'\right)\right\rangle \equiv -\frac{2}{\left\langle\mathcal{Q}_{\mathrm{p}}\right\rangle}\frac{\delta \left\langle\mathcal{Q}_{\mathrm{p}}\right\rangle}{\delta G\left(\mathbf{r},\mathbf{r}'\right)}.
\end{align}
Note that the corresponding identities in the work by Shen and Wang\cite{shenElectrostaticCorrelationsPolyelectrolyte2017}, Equations 2.41 and 2.42 and the first line of Equation 2.40, are missing a factor $-2$. The explicit form of Equation 2.40 and all subsequent equations of that work contain the correct single-chain charge-charge correlation function, so its results are unaffected.

\Cref{eq:constitutive_equation_w,eq:constitutive_equation_potential,eq:constitutive_equation_g_el} are the self-consistent equations of the RGFT for weak polyelectrolytes.
Apart from the excluded-volume model, these equations have the same mathematical form as the equations of Shen and Wang for strong polyelectrolytes.\cite{shenElectrostaticCorrelationsPolyelectrolyte2017}
The main difference lies in the renormalized single-chain partition function $\left\langle\mathcal{Q}_{\mathrm{p}}\right\rangle$ and in the single-chain charge-charge correlation function $\left\langle\hat\rho^{\mathrm{chg}}_{\boldsymbol{\alpha}1}(\mathbf{r})\hat\rho^{\mathrm{chg}}_{\boldsymbol{\alpha}1}\left(\mathbf{r}'\right)\right\rangle$, which here are averaged over both conformations and ionization states. 
The key feature of the theory is a self-consistent determination of the single-chain structure:\cite{shenElectrostaticCorrelationsPolyelectrolyte2017} the single-chain conformation is determined by effective interactions encoded in the Green's function $G$, which in turn depends on the single-chain structure through the single-chain charge-charge correlation function. 
In the limit $\left(\mathrm{pH}^{\mathrm{res}}-\mathrm{p}K_{\mathrm{a}}\right)\to +\infty$ all monomers are ionized, fluctuations of the ionization state vanish, and the electrostatic equations of our theory reduce to those of Shen and
Wang for a strong polyelectrolyte.\cite{shenElectrostaticCorrelationsPolyelectrolyte2017} 
In the opposite limit, the chains are uncharged and interact only through $W$.

\section{Bulk Theory for a Homogeneous Weak Polyelectrolyte Solution under Dialysis}
\label{sec:bulk}
Having derived the RGFT for weak polyelectrolytes, we now show how to apply it to the simplest relevant case: a homogeneous bulk solution in dialysis equilibrium with a salt reservoir.
For this model system, the equations of our theory become tractable and result in a transparent expression for the effective $\mathrm{p}K_{\mathrm{a}}$ value.
In the spirit of generic coarse-grained models,\cite{grestMolecularDynamicsSimulation1986,fredricksonFieldTheoreticSimulationsSoft2023} we assume from here on that all small ions and charged monomers have the same smearing function, $\tilde{h}(k)$, and,  therefore, the same Born radius, $b_i=b_{\mathrm{p}}\equiv b$. 
Since all charged species are monovalent, in a homogeneous phase they then have the same self-energy $u$.

This section is structured as follows.
First, in \autoref{sec:homogeneous_bulk}, we derive identities that allow us to eliminate the polymer fugacity from our theory and state the self-consistent equations for a homogeneous bulk solution.
Then, in \autoref{sec:calibrating}, we explain how to solve the equations for the polymer-free reservoir, which allows us to calibrate the small-ion activities to achieve a desired reservoir composition.
Finally, in \autoref{sec:edwards_singh}, we combine the RGFT with our recently developed variational theory for single weak polyelectrolyte chains \cite{beyerSequenceSpecificTheoryChargeRegulating2026}, enabling us to efficiently solve the self-consistent equations for a bulk solution.

\subsection{Self-Consistent Equations for a Homogeneous Bulk Solution}
\label{sec:homogeneous_bulk}
The equations of the RGFT for weak polyelectrolytes are challenging to solve because the self-energies of ions and chains make them non-local. 
For a homogeneous bulk solution with constant permittivity $\epsilon$, the equations simplify considerably.\cite{shenElectrostaticCorrelationsPolyelectrolyte2017}
In this case, the mean chemical potential field $W$, the mean electrostatic potential $\psi$ and the self-energies become independent of position.
Furthermore, the Green's function $G$ becomes translationally invariant, so that its equation is algebraic in Fourier space.

In dialysis experiments, the polymer concentration in the system rather than the polymer fugacity $\lambda_{\mathrm{p}}$ is fixed. 
We therefore first derive identities that allow us to eliminate $\lambda_{\mathrm{p}}$ from the equations of our theory.
For a homogeneous bulk solution, the renormalized single-chain partition function (\cref{eq:renormalized_single_chain_partition}) becomes
\begin{align}
\left\langle \mathcal Q_{\mathrm{p}}\right\rangle=e^{-NW}\sum_{\boldsymbol{\alpha}}\left(ge^{\psi}\right)^{\alpha N}\int\mathcal D\mathcal R\,\exp\left[-H_{\mathrm{B}1}-u_{\mathrm{p}}^{\mathrm{inst}}(\mathcal R,\boldsymbol{\alpha})\right].
\label{eq:renormalized_single_chain_partition_function}
\end{align}
Note that $W$ enters \cref{eq:renormalized_single_chain_partition_function} only through the prefactor $e^{-NW}$, which does not contribute to single-chain averages.
At the mean-field level used here, excluded volume interactions therefore do not act directly on the conformation or the ionization of the chains in a homogeneous bulk solution.
They affect the chains only indirectly, through the partitioning of small ions between the system and the reservoir, which enters the Donnan potential $\psi$ via the electroneutrality condition and the Green's function $\tilde{G}$ via the screening function.
Inserting \cref{eq:renormalized_single_chain_partition_function} into \cref{eq:density_polymer} links the polymer fugacity and the monomer density:\cite{shenElectrostaticCorrelationsPolyelectrolyte2017}
\begin{align}
    \lambda_{\mathrm{p}} = \frac{\rho_{\mathrm{p}}V}{N\left\langle \mathcal Q_{\mathrm{p}}\right\rangle}.
    \label{eq:link_fugacity_density}
\end{align}
Similarly, \cref{eq:charge_density_pe_general} results in an expression for the charge density of the polyelectrolytes,
\begin{align}
    \rho_{\mathrm{p}}^{\mathrm{chg}} = - \frac{\lambda_{\mathrm{p}}N}{V}\left\langle \mathcal Q_{\mathrm{p}}\right\rangle\left\langle \alpha\right\rangle = -\rho_{\mathrm{p}}\left\langle \alpha\right\rangle,
    \label{eq:link_charge_density_alpha}
\end{align}
where $\left\langle \alpha\right\rangle$ denotes the average degree of ionization of a single weak polyelectrolyte chain.
For the second equality in \cref{eq:link_charge_density_alpha}, we used \cref{eq:link_fugacity_density}.
Because the bulk solution is translationally invariant and isotropic, the single-chain charge-charge correlation function depends only on the distance $r\equiv\left|\mathbf{r}\right|$, and we write it in terms of the real-space, single-chain charge-charge structure factor $S_{\mathrm{p}}^{\mathrm{chg}}$:\cite{shenElectrostaticCorrelationsPolyelectrolyte2017}
\begin{align}
\lambda_{\mathrm{p}}\left\langle\mathcal{Q}_{\mathrm{p}}\right\rangle\left\langle\hat\rho_{\boldsymbol{\alpha}1}^{\mathrm{chg}}(\mathbf{r})\hat\rho_{\boldsymbol{\alpha}1}^{\mathrm{chg}}\left(\mathbf{0}\right)\right\rangle &= \frac{\rho_{\mathrm{p}}}{N}S_{\mathrm{p}}^{\mathrm{chg}}(r).
\end{align}

Using the identities derived above, we now state the self-consistent equations for a homogeneous bulk solution.
The equation for $W$ (\cref{eq:constitutive_equation_w}) becomes
\begin{align}
    \frac{W}{v} = \sum_{i\in\mathcal I} \lambda_i e^{-W-z_i\psi-u} + \rho_{\mathrm{p}}.
    \label{eq:constitutive_equation_w_homogeneous}
\end{align}
Here, the fugacities of small ions are determined by the reservoir composition (see \autoref{sec:calibrating}), whereas $\rho_{\mathrm{p}}$ is determined by the total monomer concentration.
In the bulk we have $\nabla\psi = 0$, therefore the equation for $\psi$ (\cref{eq:constitutive_equation_potential}) becomes the electroneutrality condition:
\begin{align}
    0 = \sum_{i\in\mathcal I} \lambda_i z_i e^{-W-z_i\psi-u} -\rho_{\mathrm{p}}\left\langle \alpha\right\rangle.
    \label{eq:electroneutrality}
\end{align}
Finally, in Fourier space, the equation for the Green's function (\cref{eq:constitutive_equation_g_el}) reads\cite{shenElectrostaticCorrelationsPolyelectrolyte2017} 
\begin{align}
    \tilde{G}(k) = \frac{1}{\epsilon\left[k^2+\tilde{\kappa}^2(k)\right]}.
    \label{eq:g_el_homogeneous}
\end{align}
Here, the $k$-dependent screening function $\tilde{\kappa}$ is given by\cite{shenElectrostaticCorrelationsPolyelectrolyte2017}
\begin{align}
    \epsilon \tilde{\kappa}^2(k) = \tilde{h}^2(k)\sum_{i\in\mathcal I} \lambda_i z_i^2 e^{-W-z_i\psi-u} + \frac{\rho_{\mathrm{p}}}{N}\tilde{S}_{\mathrm{p}}^{\mathrm{chg}}(k)
    \label{eq:constitutive_equation_kappa}
\end{align}
with the single-chain charge-charge structure factor
\begin{align}
\tilde{S}_{\mathrm{p}}^{\mathrm{chg}}(k) = \tilde{h}^2(k)\sum_{j=1}^{N}\sum_{m
=1}^{N}\left\langle\alpha_j\alpha_m\,e^{i\mathbf{k}\cdot\left(\mathbf{R}_j-\mathbf
{R}_m\right)}\right\rangle.
\label{eq:single_chain_structure_factor_definition}
\end{align}
The Fourier transform of the Gaussian smearing function (\cref{eq:gaussian_smearing_function}) reads
\begin{align}
   \tilde{h}(k) =  \exp\left(-\frac{b^2 k^2}{2\pi}\right).
\end{align}
Because the Green's function and the chain structure are non-linearly coupled, \crefrange{eq:constitutive_equation_w_homogeneous}{eq:g_el_homogeneous} have no closed-form solution.
In the absence of polyelectrolyte chains, the equations simplify considerably, enabling an efficient numerical solution (\autoref{sec:calibrating}).
To solve the full problem with polyelectrolytes, in \autoref{sec:edwards_singh} we approximate the single-chain structure using a recently developed variational theory for weak polyelectrolyte chains.\cite{beyerSequenceSpecificTheoryChargeRegulating2026}

\subsection{Calibrating the Reservoir}
\label{sec:calibrating}

The equations of our theory are stated in terms of the fugacities $\lambda_i$ of the small ion species, which serve as input parameters characterizing the reservoir.
To connect our equations to the dialysis setup depicted in \cref{fig:schematic}, we have to establish the mapping between the reservoir composition ($\mathrm{pH}^{\mathrm{res}}$, $c_{\mathrm{NaCl}}^{\mathrm{res}}$) and the small-ion fugacities $\lambda_i$.
To calculate the ion fugacities using \cref{eq:definition_activity}, we need to map the reservoir composition $\left(\mathrm{pH}^{\mathrm{res}},c_{\mathrm{NaCl}}^{\mathrm{res}}\right)$ to the corresponding activities of small-ion species in the reservoir $\left(a_{\ce{H+}},a_{\ce{OH-}},a_{\ce{Na+}},a_{\ce{Cl-}}\right)$.
This mapping is achieved using an algorithm originally introduced by Landsgesell et al.\cite{landsgesellGrandReactionMethodSimulations2020}
Note that it is possible to predict four ion concentrations from two parameters because there are two additional constraints present: (1) electroneutrality of the reservoir (\cref{eq:electroneutrality}) and (2) the law of mass action $K_{\mathrm{w}} = a_{\ce{H+}}a_{\ce{OH-}}$ for the autoionization of water (\cref{eq:ionic_product}).

We first derive an expression for the excess electrochemical potential of ions.
Using the general statistical-mechanical relation
$\left\langle n_i\right\rangle = -\partial_{\mu_i}\Omega$,
where the derivative is taken at fixed chemical potentials
$\mu_{\boldsymbol{\alpha}}$ of all ionization states,
the small-ion densities for a homogeneous bulk solution read\cite{wangFluctuationElectrolyteSolutions2010a}
\begin{align}
    \rho_i = \lambda_i e^{-W-z_i\psi-u}.
    \label{eq:rho_bulk_system}
\end{align}
This equation holds both in the reservoir and in the system.
Using \cref{eq:rho_bulk_system,eq:reference_chemical_potential,eq:chemical_potential_solution}, the excess electrochemical potential of ion species $i$ is identified as 
\begin{align}
    \mu_i^{\mathrm{ex}} = W + u - u^\ominus + z_i\psi.
\end{align}
Without loss of generality, we set the mean electrostatic potential in the reservoir equal to zero.
Then, the excess electrochemical potentials of all ion species are equal and given by the function
\begin{align}
    \mu^{\mathrm{ex},\mathrm{res}}(I^{\mathrm{res}}) = W^{\mathrm{res}} + u^{\mathrm{res}} - u^\ominus,
\end{align}
which depends on the reservoir composition only through the ionic strength,
\begin{align}
    I^{\mathrm{res}} = \frac{1}{2}\sum_{i\in\mathcal I} \rho_i^{\mathrm{res}}.
\end{align}
The expression for $W^{\mathrm{res}}$ follows directly from \cref{eq:constitutive_equation_w_homogeneous}:
\begin{align}
    W^{\mathrm{res}} = 2vI^{\mathrm{res}}.
    \label{eq:excluded_volume_contribution}
\end{align}
We neglect the effect of the dissolved ions on the permittivity of the reservoir and set it equal to the permittivity $\epsilon^{\ominus}$ of the reference state.
The Born solvation energy then cancels in $u^{\mathrm{res}}-u^{\ominus}$, which contains only the effect of electrostatic correlations.
The correlation contribution to the electrostatic self-energy then follows by combining \cref{eq:self-energies-variational,eq:g_el_homogeneous,eq:born_energy}:
\begin{align}
\begin{split}
    u^{\mathrm{res}} - u^\ominus
    &= -\frac{I^{\mathrm{res}}}{2\pi^2\epsilon^\ominus}\int_0^\infty\mathrm{d}k\,\frac{\tilde{h}^4(k)}{\epsilon^\ominus k^2 + 2\tilde{h}^2(k)I^{\mathrm{res}}}.
    \label{eq:self-energy_contribution}
\end{split}
\end{align}
Note that in the point-charge limit $\tilde{h}(k)\to 1$, this expression reduces to the Debye--Hückel limiting law.\cite{wangFluctuationElectrolyteSolutions2010a}
In general, the $k$-space integral has to be evaluated numerically.
Combining \cref{eq:excluded_volume_contribution,eq:self-energy_contribution}, the excess electrochemical potential of ions reads
\begin{align}
    \mu^{\mathrm{ex},\mathrm{res}}(I^{\mathrm{res}}) &= 2vI^{\mathrm{res}} -\frac{I^{\mathrm{res}}}{2\pi^2\epsilon^\ominus}\int_0^\infty\mathrm{d}k\,\frac{\tilde{h}^4(k)}{\epsilon^\ominus k^2 + 2\tilde{h}^2(k)I^{\mathrm{res}}}.
    \label{eq:excess_chemical_potential}
\end{align}

With an expression for the excess electrochemical potential in hand, we determine the ion activities in the reservoir for given $\left(\mathrm{pH}^{\mathrm{res}},c_{\mathrm{NaCl}}^{\mathrm{res}}\right)$ using the method introduced by Landsgesell et al.\cite{landsgesellGrandReactionMethodSimulations2020}
Because the mean electrostatic potential in the reservoir vanishes and all ions have the same excess electrochemical potential, their activities are $a_i=\left(\rho_i^{\mathrm{res}}/\rho^{\ominus}\right)\exp\left[\mu^{\mathrm{ex},\mathrm{res}}\left(I^{\mathrm{res}}\right)\right]$ (\cref{eq:chemical_potential_solution,eq:definition_activity}).
Using the definition of $\mathrm{pH}^{\mathrm{res}}$ (\cref{eq:definition_pH}), the ionic product of water ($K_{\mathrm{w}}=a_{\ce{H+}}a_{\ce{OH-}}\equiv 10^{-\mathrm{p}K_{\mathrm{w}}}$), and the electroneutrality condition (\cref{eq:electroneutrality}), we obtain the following expressions for the ion densities in the reservoir:\cite{landsgesellGrandReactionMethodSimulations2020}
\begin{align}
    \rho_{\ce{H+}}^{\mathrm{res}} &= \rho^{\ominus}\,10^{-\mathrm{pH}^{\mathrm{res}}}\exp\left[-\mu^{\mathrm{ex},\mathrm{res}}\left(I^{\mathrm{res}}\right)\right],\label{eq:rho_H_res}\\
    \rho_{\ce{OH-}}^{\mathrm{res}} &= \rho^{\ominus}\,10^{\mathrm{pH}^{\mathrm{res}}-\mathrm{p}K_{\mathrm{w}}}\exp\left[-\mu^{\mathrm{ex},\mathrm{res}}\left(I^{\mathrm{res}}\right)\right],\label{eq:rho_OH_res}\\
    \rho_{\ce{Na+}}^{\mathrm{res}} &= \frac{\rho^{\ominus}c_{\mathrm{NaCl}}^{\mathrm{res}}}{c^{\ominus}}+\max\left(0,\,\rho_{\ce{OH-}}^{\mathrm{res}}-\rho_{\ce{H+}}^{\mathrm{res}}\right),\label{eq:rho_Na_res}\\
    \rho_{\ce{Cl-}}^{\mathrm{res}} &= \frac{\rho^{\ominus}c_{\mathrm{NaCl}}^{\mathrm{res}}}{c^{\ominus}}+\max\left(0,\,\rho_{\ce{H+}}^{\mathrm{res}}-\rho_{\ce{OH-}}^{\mathrm{res}}\right).\label{eq:rho_Cl_res}
\end{align}
The last terms in \cref{eq:rho_Na_res,eq:rho_Cl_res} account for the strong acid ($\ce{HCl}$) or base ($\ce{NaOH}$) that is added to adjust the pH value of the reservoir.
Summing \crefrange{eq:rho_H_res}{eq:rho_Cl_res} results in an implicit equation for the reservoir ionic strength:
\begin{align}
    \frac{I^{\mathrm{res}}}{\rho^{\ominus}} = \frac{c_{\mathrm{NaCl}}^{\mathrm{res}}}{c^{\ominus}}
    + 10^{-\min\left(\mathrm{pH}^{\mathrm{res}},\,\mathrm{p}K_{\mathrm{w}}-\mathrm{pH}^{\mathrm{res}}\right)}
    \exp\left[-\mu^{\mathrm{ex},\mathrm{res}}\left(I^{\mathrm{res}}\right)\right].
    \label{eq:ionic_strength_closure}
\end{align}
We solve \cref{eq:ionic_strength_closure} numerically via fixed-point iteration, starting from the ideal approximation ($\mu^{\mathrm{ex},\mathrm{res}}=0$) and evaluating the $k$-space integral in $\mu^{\mathrm{ex},\mathrm{res}}$ (\cref{eq:excess_chemical_potential}) numerically.
The converged reservoir ionic strength $I^{\mathrm{res}}$ enables us to calculate the ion densities through \crefrange{eq:rho_H_res}{eq:rho_Cl_res} and, by inverting \cref{eq:rho_bulk_system}, the fugacities
\begin{align}
    \lambda_i = \rho_i^{\mathrm{res}}\exp\left[\mu^{\mathrm{ex},\mathrm{res}}\left(I^{\mathrm{res}}\right)+u^{\ominus}\right].
    \label{eq:fugacity_reservoir}
\end{align}

\subsection{Variational Treatment of the Renormalized Single-Chain Problem}
\label{sec:edwards_singh}

Solving the bulk equations presented in \autoref{sec:homogeneous_bulk} requires us to solve a renormalized single-chain problem for given $W$, $\psi$, and $\tilde{G}(k)$ to obtain the degree of ionization $\left\langle \alpha\right\rangle$ and the single-chain charge-charge structure factor $\tilde{S}_{\mathrm{p}}^{\mathrm{chg}}(k)$.
In \cref{sec:esi_renormalized_single_chain_problem}, we derive an alternative expression for the renormalized single-chain partition function (\cref{eq:renormalized_single_chain_partition_function}), 
\begin{align}
\left\langle \mathcal Q_{\mathrm{p}}\right\rangle &= e^{-NW}\sum_{\boldsymbol{\alpha}}\int\mathcal D\mathcal R\,e^{-H},
\label{eq:single_chain_partition_function_homogeneous}
\end{align}
with the effective single-chain Hamiltonian 
\begin{align}     
H &\equiv H_{\mathrm{B}1} + \sum_{j<m}\alpha_j\alpha_m U\left(\mathbf{R}_j-\mathbf{R}_m\right) - \ln\left(\overline{g}\right)\sum_{j=1}^{N}\alpha_j.
\label{eq:full_hamiltonian}
\end{align}
Here, $\mathbf{R}_j$ is the position of the $j^{\mathrm{th}}$ monomer and $U(\mathbf{r})\equiv\left(h_{\mathrm{p}} * G * h_{\mathrm{p}}\right)(\mathbf{r})$ is the effective pair potential between two ionized monomers.
The effective statistical weight of an ionized monomer reads 
\begin{align}
        \overline{g} \equiv g\,e^{\psi-u} = 10^{\mathrm{pH}^{\mathrm{res}}-\mathrm{p}K_{\mathrm{a}}}e^{\psi-\left(u-u^{\ominus}\right)}.
    \label{eq:effective_monomer_weight}
\end{align}
It accounts for the reservoir pH, the mean electrostatic potential, and the excess self-energy $u-u^{\ominus}$ of an ionized monomer relative to the reference state.
In the following, we use a Gaussian chain model for the bonded interactions,
\begin{align}
    H_{\mathrm{B}1}=\frac{3}{2l^2}\sum_{j=2}^{N}\left(\mathbf{R}_j-\mathbf{R}_{j-1}\right)^2,
    \label{eq:gaussian_chain_hamiltonian}
\end{align}
with the Kuhn length $l$.

Solving the renormalized single-chain problem given in \cref{eq:single_chain_partition_function_homogeneous} exactly is impossible because of the pairwise interactions described by the potential $U(\mathbf{r})$.
Previous works on neutral and charged polymers employed a range of variational methods to solve effective single-chain problems coupled to various field-theoretic descriptions.\cite{muthukumarExtrapolationFormulasPolymer1982,muthukumarDoubleScreeningPolyelectrolyte1996,shenElectrostaticCorrelationsPolyelectrolyte2017,linUnifiedAnalyticalTheory2020}
Inspired by these earlier works, we use our recently developed variational theory for single weak polyelectrolyte chains\cite{beyerSequenceSpecificTheoryChargeRegulating2026} to approximate the solution of the renormalized single-chain problem.
In the variational approach, we approximate the interactions through a trial Hamiltonian,\cite{beyerSequenceSpecificTheoryChargeRegulating2026}
\begin{align}
    H_0 = \frac{3}{2l_{\mathrm{r}}^2}\sum_{j=2}^{N}\left(\mathbf{R}_j-\mathbf{R}_{j-1}\right)^2 + \sum_{j=1}^N \alpha_j\phi_j.
    \label{eq:trial_hamiltonian}
\end{align}
Here, $l_{\mathrm{r}}$ is a renormalized Kuhn length, which models the effects of electrostatic repulsion on the chain conformation through a uniform expansion of all bonds.\cite{edwardsSizePolymerMolecule1979, doi1988theory}
The $N$ site fields $\phi_j$ account for the effects of the local electrostatic environment on monomer ionization\cite{beyerSequenceSpecificTheoryChargeRegulating2026} and are related to effective $\mathrm{p}K_{\mathrm{a}}$ values (see below).
$l_{\mathrm{r}}$ and $\phi_j$ constitute a set of $N+1$ variational parameters that are to be optimized to approximate the true underlying distribution generated by $H$ as accurately as possible.
Compared to the full Hamiltonian $H$ given in \cref{eq:full_hamiltonian}, the trial Hamiltonian has the advantage that it is exactly solvable.
In the appendix (\autoref{sec:esi:trial_hamiltonian}), we derive closed-form expressions for the single-chain charge-charge structure factor,
\begin{widetext}
\begin{align}
        \tilde{S}_{\mathrm{p}}^{\mathrm{chg}}(k) = \tilde{h}^2(k)\left[\sum_{j=1}^{N}\left\langle \alpha_j\right\rangle+2\sum_{j<m}\left\langle \alpha_j\right\rangle\left\langle \alpha_m\right\rangle\exp\left(-\frac{k^2l_{\mathrm{r}}^2\left|j-m\right|}{6}\right)\right],
        \label{eq:structure_factor_closure}
\end{align}
\end{widetext}
and the site-resolved ionization degrees,
\begin{align}
    \left\langle \alpha_j\right\rangle=\frac{1}{1+e^{\phi_j}}.
    \label{eq:alpha_mean_field}
\end{align}
Here, $\left\langle\dots\right\rangle$ denotes an average with respect to the weight $e^{-H_0}$.

To determine the variational parameters of the trial Hamiltonian, we apply the Edwards--Singh variational method to the squared end-to-end distance $\left(\mathbf{R}_N-\mathbf{R}_1\right)^2$ and to the monomer degrees of ionization $\alpha_1,\dots,\alpha_N$.
After some algebraic manipulations presented in \autoref{sec:si:renormalized_kuhn_length} and \autoref{sec:si:mean_fields} of the appendix, we arrive at a set of $N+1$ coupled, self-consistent equations.
The equation for the renormalized Kuhn length reads
\begin{align}
    \frac{1}{l^2}-\frac{1}{l_{\mathrm{r}}^2} &= \frac{1}{9(N-1)}\sum_{j<m}\left\langle \alpha_j\right\rangle\left\langle\alpha_m\right\rangle(j-m)^2K_{jm}\left(l_{\mathrm{r}}\right),
    \label{eq:renormalized_kuhn_length}
\end{align}
with matrix elements
\begin{align}
        K_{jm}\left(l_{\mathrm{r}}\right) &= \frac{1}{2\pi^2}\int_0^\infty\mathrm{d}k\,k^4\,\tilde{h}^2(k)\tilde{G}(k)\exp\left(-\frac{k^2l_{\mathrm{r}}^2\left|j-m\right|}{6}\right).
\end{align}
The site fields $\phi_j$ are determined by a set of $N$ equations,
\begin{align}
    \phi_j &= -\ln \overline{g} + \sum_{m\neq j}\left\langle \alpha_m\right\rangle J_{jm}\left(l_{\mathrm{r}}\right),
    \label{eq:mean_fields}
\end{align}
with matrix elements
\begin{align}
        J_{jm}\left(l_{\mathrm{r}}\right) &= \frac{1}{2\pi^2}\int_0^\infty\mathrm{d}k\,k^2\,\tilde{h}^2(k)\tilde{G}(k)\exp\left(-\frac{k^2l_{\mathrm{r}}^2\left|j-m\right|}{6}\right).
    \label{eq:matrix_elements_j}
\end{align}
Note that in the point-charge limit for isolated chains ($\tilde{h}(k)\to 1,\,\rho_{\mathrm{p}}\to 0$), \cref{eq:renormalized_kuhn_length,eq:mean_fields} almost reduce to the self-consistent equations of the single-chain theory derived in ref~\citenum{beyerSequenceSpecificTheoryChargeRegulating2026}.
The only difference is that \cref{eq:mean_fields} accounts for the Debye--Hückel correlation energy of the charged monomers through $\overline{g}$, which was neglected in the previous single-chain theory.

\Cref{eq:constitutive_equation_w_homogeneous,eq:electroneutrality,eq:g_el_homogeneous,eq:renormalized_kuhn_length,eq:mean_fields}
form a closed set of $N+4$ equations for the mean chemical potential field $W$, the Donnan potential $\psi$, the Green's function $\tilde{G}(k)$, the renormalized Kuhn length $l_{\mathrm{r}}$, and the site fields $\phi_j$.
We solved these equations numerically using Newton's method.

Note that the Edwards--Singh method provides the single-chain averages $\left\langle\alpha_j\right\rangle$ and $\tilde{S}_{\mathrm{p}}^{\mathrm{chg}}(k)$, but not the renormalized single-chain partition function $\left\langle\mathcal{Q}_{\mathrm{p}}\right\rangle$.
This quantitiy is not required for systems with a prescribed polymer concentration like a weak polyelectrolyte solution under dialysis.
However, appyling the approach introduced in this work to phase coexistence in coacervates and biomolecular condensates additionally requires $\left\langle\mathcal{Q}_{\mathrm{p}}\right\rangle$; the equations of \autoref{sec:homogeneous_bulk} then have to be combined with a single-chain treatment that also allows to calculate the single-chain free energy, such as single-chain simulations.

\section{Results and Discussion}
\label{sec:results}

\subsection{Analytical Decomposition of the Effective $\mathrm{p}K_{\mathrm{a}}$ Value}
\label{sec:decomposition_pka}

Although the self-consistent equations for the renormalized single-chain problem cannot be solved in closed form, combining \cref{eq:ideal_henderson_hasselbalch,eq:alpha_mean_field,eq:mean_fields} results in a transparent expression for the effective $\mathrm{p}K_{\mathrm{a}}$ value of monomer $j$:
\begin{widetext}
\begin{align}
\begin{split}
    \mathrm{p}K_{\mathrm{a},j}^\mathrm{eff} &\equiv \mathrm{pH}^{\mathrm{res}}-\log_{10}\frac{\left\langle \alpha_j\right\rangle}{1-\left\langle \alpha_j\right\rangle}\\
    &= \mathrm{p}K_{\mathrm{a}}\underbrace{-\frac{\psi}{\ln(10)}}_{\text{Donnan effect}}+\underbrace{\frac{u^{\mathrm{B}}-u^{\ominus}}{\ln(10)}}_{\text{Born solvation}}+\underbrace{\frac{u-u^{\mathrm{B}}}{\ln(10)}}_{\text{ionic atmosphere}}+\underbrace{\frac{1}{\ln(10)}\sum_{m\neq j}\left\langle \alpha_m\right\rangle J_{jm}}_{\text{intrachain interactions}}.
    \label{eq:effective_pK}
\end{split}
\end{align}
\end{widetext}
\Cref{eq:effective_pK} is the key result of this work; it demonstrates that electrostatic interactions influence weak polyelectrolyte charge regulation through four distinct effects: (1) the Donnan effect, (2) the Born solvation contribution, (3) the interaction of the ionized monomers with their ionic atmosphere, and (4) the screened intrachain interactions between ionized monomers.
Because the effective $\mathrm{p}K_{\mathrm{a}}$ values explicitly depend on the ionization degrees $\alpha_1,\alpha_2,...\alpha_N$ through the contributions 1, 3, and 4, the ionization response does not follow a simple Henderson--Hasselbalch type behavior.

The Donnan effect is the only contribution that is already present in mean-field theory\cite{landsgesellSimulationsIonizationEquilibria2019, landsgesellGrandReactionMethodSimulations2020,landsgesellPHDependentSwellingWeak2022,beyerExplainingGiantApparent2023} and is independent of the monomer identity.
Note, however, that the Donnan potential obtained here differs from its mean-field value: the electroneutrality condition (\cref{eq:electroneutrality}) contains the self-energy $u$ and the field $W$, which differ between the system and the reservoir.
Electrostatic correlations therefore influence charge regulation not only directly, through the ionic-atmosphere and intrachain terms discussed below, but also indirectly, through the Donnan term.
For a weak polyacid solution, the Donnan potential $\psi$ is always negative and therefore raises the effective $\mathrm{p}K_{\mathrm{a}}$.
As discussed in more detail elsewhere,\cite{landsgesellGrandReactionMethodSimulations2020,landsgesellPHDependentSwellingWeak2022,beyerExplainingGiantApparent2023,kosovanReplyCommentSimulations2023,wengMolecularOriginsPH2026} the Donnan effect can also be interpreted as a pH-difference between the system and the reservoir:
\begin{align}
  \mathrm{pH}^{\mathrm{sys}} = \mathrm{pH}^{\mathrm{res}} + \frac{\psi}{\ln(10)} . 
\end{align}
This interpretation is consistent with experimental practice: a pH meter is always inserted into a \emph{single} phase, either the reservoir or the system. 
Because only differences in electrostatic potential are observable, the mean electrostatic potential of a phase does not affect the pH measured within it. 
The difference in electrostatic potential between the system and the reservoir (the Donnan potential) is therefore proportional to the pH difference between them.

The Born solvation contribution reads
\begin{align}
    \frac{u^{\mathrm{B}}-u^{\ominus}}{\ln(10)} = \frac{1}{\ln(10)}\frac{1}{8\pi b}\left(\frac{1}{\epsilon}-\frac{1}{\epsilon^{\ominus}}\right),
\end{align}
where $\epsilon$ is the permittivity of the system and $\epsilon^\ominus$ the permittivity of the reservoir. 
It is the difference between the solvation free energies of an ion in the system and in the reservoir.
A lower permittivity in the system, as expected for polymer-rich phases, makes this contribution positive: ionized monomers are less favorably solvated, and the effective $\mathrm{p}K_{\mathrm{a}}$ increases.
Conversely, a higher permittivity decreases the effective $\mathrm{p}K_{\mathrm{a}}$.
In the following, we assume that the system and the reservoir have the same permittivity, $\epsilon=\epsilon^{\ominus}$, so that the Born solvation contribution vanishes and $u-u^{\ominus}$ contains only the effect of electrostatic correlations.

Like the Born solvation contribution, the remaining two contributions to the effective $\mathrm{p}K_{\mathrm{a}}$ are not captured by mean-field theory.
In contrast to the Born term, which is a property of a single ion, they arise from correlations between charges: the interaction of an ionized monomer with its ionic atmosphere and with the other ionized monomers of the same chain.
In the past, they have been collectively termed the ``polyelectrolyte effect''.\cite{landsgesellGrandReactionMethodSimulations2020,landsgesellPHDependentSwellingWeak2022,beyerExplainingGiantApparent2023,kosovanReplyCommentSimulations2023}
\Cref{eq:effective_pK} shows that the polyelectrolyte effect combines two physically distinct contributions of opposite sign.
A small net polyelectrolyte effect therefore does not imply that electrostatic correlations are weak.
Using \cref{eq:g_el_homogeneous,eq:constitutive_equation_kappa}, the correlation contribution to the self-energy reads
\begin{align}
    u - u^{\mathrm{B}}
    = -\frac{1}{4\pi^2}\int_0^\infty\mathrm{d}k\,\tilde{h}^2(k)\,\tilde{\kappa}^2(k)\,\tilde{G}(k).
    \label{eq:self-energy_correlation_system}
\end{align}
Because the integrand is positive, this contribution is always negative and lowers the effective $\mathrm{p}K_{\mathrm{a}}$.
Like the Donnan and Born contributions, the correlation contribution to the self-energy does not depend on the monomer identity.
However, the ionic atmosphere of a monomer comprises not only small ions but also the ionized monomers of the polyelectrolyte chains, which contribute to the screening function $\tilde{\kappa}$ through the single-chain charge-charge structure factor (\cref{eq:constitutive_equation_kappa}).
This contribution therefore depends on the chain conformation.
The magnitude of the correlation contribution to the self-energy increases with the concentration of salt and charged monomers.

The contribution due to the repulsive intrachain interactions between ionized monomers always suppresses ionization and thus raises the effective $\mathrm{p}K_{\mathrm{a}}$ value.
It accounts for the collective contribution of small ions and polyelectrolytes to screening through the $\tilde{G}$-dependence of the coupling matrix $J_{jm}$.
In contrast to the Donnan and self-energy contributions, the intrachain contribution depends on the position of the monomer along the chain, because the local electrostatic environment experienced by each monomer is different.\cite{beyerChargeRegulationEffects2025,beyerSequenceSpecificTheoryChargeRegulating2026}
Furthermore, this contribution depends on the chain conformation through the dependence of $J_{jm}$ on the renormalized Kuhn length $l_{\mathrm{r}}$.

\subsection{Numerical Results}

To illustrate the predictions of our theory, we solved the self-consistent equations numerically for a homogeneous bulk solution, as
described in \autoref{sec:edwards_singh}.
We set the degree of polymerization to $N=50$, the bare Kuhn length to $l = 0.5\,\mathrm{nm}$, the monomer $\mathrm{p}K_{\mathrm{a}}$ to $5.0$, the Born radius to $b = 0.25\,\mathrm{nm}$, the excluded volume parameter to $v=0.05\,\mathrm{nm}^3$, the relative permittivity to $\varepsilon_{\mathrm{r}} = 78.4$, and the temperature to $T=298.15\,\mathrm{K}$.
The monomer concentration $c_{\mathrm{p}}$ and the reservoir composition ($\mathrm{pH}^{\mathrm{res}}$, $c_{\mathrm{NaCl}}^{\mathrm{res}}$) were varied and are stated with each result.

\begin{figure}
\centering
\includegraphics[width=\columnwidth]{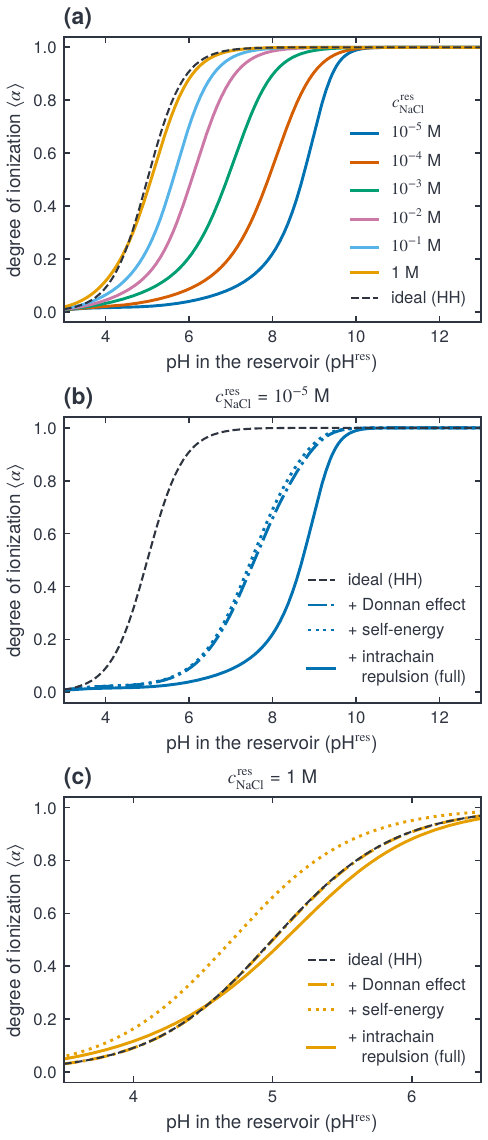}
\caption{\label{fig:titration} 
(a): Titration curves $\left\langle\alpha\right\rangle$ of a weak polyelectrolyte solution under dialysis as a function of $\mathrm{pH}^{\mathrm{res}}$, for reservoir salt concentrations between $c_{\mathrm{NaCl}}^{\mathrm{res}}=10^{-5}\,\mathrm{M}$ and $1\,\mathrm{M}$ at a fixed monomer concentration $c_{\mathrm{p}}=3\cdot 10^{-2}\,\mathrm{M}$.
The black dashed line is the ideal ionization behavior calculated using the Henderson--Hasselbalch equation.
(b,c): Titration curves for $c_{\mathrm{NaCl}}^{\mathrm{res}}=10^{-5}\,\mathrm{M}$ and $1\,\mathrm{M}$, decomposed into the contributions defined in \cref{eq:effective_pK} (see also \cref{eq:alpha_donnan,eq:alpha_donnan_self}).
}
\end{figure}

\subsubsection{Titration Curves}
\Cref{fig:titration}a shows titration curves $\left\langle\alpha\right\rangle$ as a function of $\mathrm{pH}^{\mathrm{res}}$, for reservoir salt concentrations between $10^{-5}\,\mathrm{M}$ and $1\,\mathrm{M}$ at a fixed monomer concentration $c_{\mathrm{p}}=3\cdot 10^{-2}\,\mathrm{M}$.
As a reference, the prediction by the Henderson--Hasselbalch equation is also shown (black dashed line).
For all salt concentrations except the highest ($c_{\ce{NaCl}}^{\mathrm{res}}=1\,\mathrm{M}$), ionization is suppressed relative to the Henderson--Hasselbalch prediction over a broad range of pH values. 
The suppression weakens as the salt concentration
increases; at $c_{\ce{NaCl}}^{\mathrm{res}}=1\,\mathrm{M}$, ionization is even slightly enhanced at low $\mathrm{pH}^{\mathrm{res}}$.
As explained in \autoref{sec:decomposition_pka}, the ionization is governed by the interplay of the Donnan effect, the self-energy contribution and the repulsive intrachain interactions.
At low salt concentrations, the Donnan effect is strong and therefore the pH value in the system is much lower than in the reservoir.
Furthermore, intrachain repulsions are barely screened, leading to a large energetic penalty for highly ionized states of the weak polyelectrolyte chains.
Both effects suppress ionization strongly, and the self-energy contribution, which always enhances ionization, is too weak to compensate for them.
As the salt concentration increases, the Donnan and intrachain contributions weaken, whereas the self-energy contribution grows. 
At $c_{\ce{NaCl}}^{\mathrm{res}}=1\,\mathrm{M}$, this effect causes the enhanced ionization at low $\mathrm{pH}^{\mathrm{res}}$.

To separate the contributions to weak polyelectrolyte charge regulation, we evaluated $\left\langle \alpha\right\rangle$ (\cref{eq:alpha_mean_field}) with the converged fields of the full theory, retaining only the Donnan term, 
\begin{align}
    \left\langle \alpha \right\rangle_{\text{Donnan}} \equiv \frac{1}{1+10^{\mathrm{p}K_{\mathrm{a}}-\mathrm{pH}^{\mathrm{res}}}e^{-\psi}}\label{eq:alpha_donnan}
\end{align}
or the Donnan and self-energy terms,
\begin{align}
    \left\langle \alpha \right\rangle_{\text{Donnan+self-energy}} \equiv \frac{1}{1+10^{\mathrm{p}K_{\mathrm{a}}-\mathrm{pH}^{\mathrm{res}}}e^{-\psi + u-u^{\ominus}}}.\label{eq:alpha_donnan_self}
\end{align}
\Cref{fig:titration}b shows the decomposed titration curves for $c_{\ce{NaCl}}^{\mathrm{res}}=10^{-5}\,\mathrm{M}$. 
The Donnan effect alone (dash-dotted line) shifts the effective $\mathrm{p}K_{\mathrm{a}}$ by more than two pH units. 
Adding the self-energy contribution (dotted line) slightly enhances ionization, but the effect is negligible compared to the magnitude of the Donnan effect.
The intrachain repulsion (solid line) suppresses ionization further, but less than the Donnan effect does.
A different picture emerges at large salt concentration ($c_{\ce{NaCl}}^{\mathrm{res}}=1\,\mathrm{M}$, \Cref{fig:titration}c): the Donnan effect almost vanishes, and the corresponding curve (dash-dotted line) nearly coincides with the ideal Henderson--Hasselbalch prediction.
Adding the self-energy contribution (dotted line) strongly enhances ionization over the entire range of $\mathrm{pH}^{\mathrm{res}}$.
Also adding the intrachain contribution shifts the titration curve in the opposite direction and almost cancels the enhancement due to the self-energy (solid line).
The resulting titration curve is therefore nearly ideal, with a crossover from slightly enhanced to slightly suppressed ionization at $\mathrm{pH}^{\mathrm{res}}\approx  4.5$.
These results show that weak polyelectrolyte charge regulation is governed by a delicate balance of competing effects, whose magnitudes depend sensitively on salt concentration and the pH value.

\subsubsection{Chain Size}

\begin{figure}
\centering
\includegraphics[width=\columnwidth]{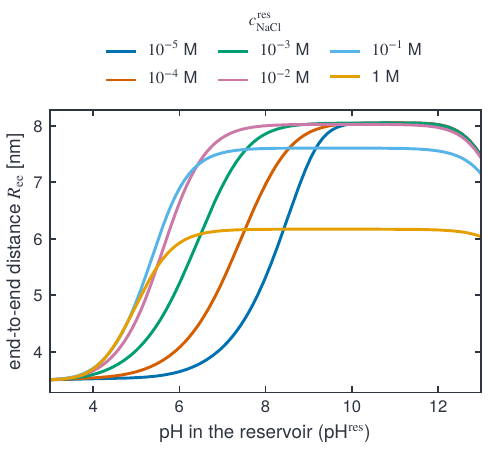}
\caption{\label{fig:chain_size} 
End-to-end distance $R_{\mathrm{ee}}$ as a function of $\mathrm{pH}^{\mathrm{res}}$ for a weak polyelectrolyte solution in dialysis equilibrium with a salt reservoir, at a monomer concentration of $c_{\mathrm{p}}=3\cdot 10^{-2}\,\mathrm{M}$ and reservoir salt concentrations from $c_{\mathrm{NaCl}}^{\mathrm{res}}=10^{-5}\,\mathrm{M}$ to $1\,\mathrm{M}$.
}
\end{figure}

In addition to the degree of ionization, our theory also predicts the conformation of the weak polyelectrolyte chains.
\Cref{fig:chain_size} shows the end-to-end distance $R_{\mathrm{ee}}$ as a function of $\mathrm{pH}^{\mathrm{res}}$ for the same parameters as \cref{fig:titration}a: a solution with monomer concentration $c_{\mathrm{p}}=3\cdot 10^{-2}\,\mathrm{M}$ in dialysis equilibrium with reservoirs of salt concentration $c_{\mathrm{NaCl}}^{\mathrm{res}}=10^{-5}$ to $1\,\mathrm{M}$.
At all salt concentrations, $R_{\mathrm{ee}}$ depends non-monotonically on $\mathrm{pH}^{\mathrm{res}}$: as $\mathrm{pH}^{\mathrm{res}}$ increases, the chain swells, reaches a plateau, and shrinks again for $\mathrm{pH}^{\mathrm{res}}\gtrsim 12$.
Added salt shifts the onset of swelling to lower $\mathrm{pH}^{\mathrm{res}}$ because it shifts the onset of ionization (\cref{fig:titration}a) and swelling is driven by the electrostatic repulsion between ionized monomers.
At the same time, added salt lowers the plateau because increased electrostatic screening reduces repulsion between monomers.
Stronger electrostatic screening also explains the shrinking at $\mathrm{pH}^{\mathrm{res}}\gtrsim 12$: setting such a high $\mathrm{pH}^{\mathrm{res}}$ requires titrating the reservoir with the strong base \ce{NaOH}, which raises its ionic strength and thus enhances screening.
The observed deswelling at high $\mathrm{pH}^{\mathrm{res}}$ has also been reported in coarse-grained simulation studies of weak polyelectrolyte solutions,\cite{landsgesellGrandReactionMethodSimulations2020} and in experiments and simulations of hydrogels,\cite{tangSwellingBehaviorsHydrogels2020, landsgesellPHDependentSwellingWeak2022} but is not captured by constant-pH simulations\cite{kosovanReplyCommentSimulations2023} and our earlier single-chain theory.\cite{beyerSequenceSpecificTheoryChargeRegulating2026}

\section{Conclusion and Outlook}
\label{sec:conclusion}

We have derived a field theory for weak polyelectrolyte solutions at finite concentration that accounts for electrostatic fluctuations, chain conformations, and the Donnan effect.
Starting from a particle-based model of a weak polyelectrolyte solution under dialysis, we transformed the grand-canonical partition function into an exact field theory and approximated it using the Gibbs--Bogoliubov--Feynman variational principle with a Gaussian reference action.
The resulting self-consistent equations generalize the RGFT of Shen and Wang\cite{shenElectrostaticCorrelationsPolyelectrolyte2017} to weak polyelectrolytes.
For a homogeneous bulk solution, the theory results in a set of self-consistent equations coupled to a renormalized single-chain problem.
We solved this single-chain problem approximately using the Edwards--Singh variational method.

The key result of our theory is a transparent expression for the effective $\mathrm{p}K_{\mathrm{a}}$ of each monomer (\cref{eq:effective_pK}).
It separates four contributions: the Donnan potential, which suppresses ionization equally for all monomers; the Born self-energy of ionized monomers, which depends on the local permittivity and can either enhance or suppress ionization; the correlation contribution to the self-energy, which enhances ionization; and the screened intrachain interactions, which suppress ionization and depend on the position of the monomer along the chain.
Because the effective $\mathrm{p}K_{\mathrm{a}}$ itself depends on the degrees of ionization, the titration curves are not simply Henderson--Hasselbalch curves shifted to an effective $\mathrm{p}K_{\mathrm{a}}$, and their shape is more complex.

Our numerical results show that charge regulation results from a delicate balance of these contributions.
At low salt concentration, the Donnan effect dominates and, together with the intrachain repulsion, strongly suppresses ionization.
At high salt concentration, the Donnan effect almost vanishes, and the correlation and intrachain contributions, which have opposite signs, nearly cancel, so that the titration curve is almost ideal although each of these two contributions alone is substantial.
Our theory also captures the deswelling of the chains at high $\mathrm{pH}^{\mathrm{res}}$, which results from the increased electrostatic screening caused by the \ce{NaOH} added to the reservoir; constant-pH simulations and our earlier single-chain theory miss this effect.

Because it is inexpensive to evaluate and its single-chain part already resolves individual monomers, the framework developed in this work provides a natural starting point for sequence-specific theories of polyampholytes and intrinsically disordered proteins.
Such theories are needed to understand the pH gradients that biomolecular condensates sustain relative to their surroundings;\cite{daiBiomolecularCondensatesRegulate2024,ausserwogerBiomolecularCondensatesSustain2026} despite recent progress,\cite{wengMolecularOriginsPH2026} consistently predicting these gradients has so far eluded both theory and simulations.
Extending the single-chain problem to intrinsically disordered proteins will require accounting for excluded-volume fluctuations, which stabilize single chains against collapse driven by electrostatic attraction.\cite{sawleTheoreticalMethodCompute2015}
Because the Donnan effect and the polyelectrolyte effect are treated on the same footing, such an extension offers a route towards a quantitative, sequence-specific theory of pH gradients in biomolecular condensates.

\begin{acknowledgments}
I thank Prof. Dr. Helmut Grubm\"{u}ller for his support and for the freedom to pursue this project independently. 
Support from the Max Planck Society is gratefully acknowledged.
Generative AI (Claude, Anthropic and ChatGPT, Open\-AI) was used to assist with derivations, coding, language editing, proofreading of the manuscript, and with writing the LaTeX/Ti\textit{k}Z code for the schematic in \cref{fig:schematic}.
\end{acknowledgments}

\section*{Conflict of Interest}
\noindent The author has no conflicts to disclose.

\appendix 

\section{Derivation of the Variational Equations for the Renormalized Single-Chain Problem}
\label{sec:si_edwards_singh}

Here, we provide a detailed derivation of the variational equations used to approximate the renormalized single-chain problem (\crefrange{eq:renormalized_kuhn_length}{eq:matrix_elements_j}).
We use the variational method that Edwards and Singh developed for neutral polymers\cite{edwardsSizePolymerMolecule1979,doi1988theory} and that was later applied to polyelectrolytes\cite{haConformationsPolyelectrolyteChain1992} and intrinsically disordered proteins.\cite{sawleTheoreticalMethodCompute2015}
The derivation closely follows the work of Sawle and Ghosh for chains with fixed charges\cite{sawleTheoreticalMethodCompute2015} and our extension to charge-regulating chains.\cite{beyerSequenceSpecificTheoryChargeRegulating2026}
In contrast to these works, it applies to arbitrary electrostatic pair potentials and is not restricted to the Debye--H\"uckel potential.
For chains with fixed charges, Lin et al.\ used a similar variational approach with intrachain interactions that are screened by the other chains.\cite{linUnifiedAnalyticalTheory2020}

\subsection{Renormalized Single-Chain Problem for a Homogeneous Bulk Solution}
\label{sec:esi_renormalized_single_chain_problem}

We first derive the representation of the renormalized single-chain partition function given in \cref{eq:single_chain_partition_function_homogeneous} of the main text.
As stated in \cref{eq:renormalized_single_chain_partition_function}, the renormalized single-chain partition function for a homogeneous bulk solution reads
\begin{align}
        \left\langle \mathcal Q_{\mathrm{p}}\right\rangle=e^{-NW}\sum_{\boldsymbol{\alpha}}\left(ge^{\psi}\right)^{\alpha N}\int\mathcal D\mathcal R\,\exp\left[-H_{\mathrm{B}1}-u_{\mathrm{p}}^{\mathrm{inst}}(\mathcal R,\boldsymbol{\alpha})\right],
        \label{eq:si_partition_function}
\end{align}
with the instantaneous polyelectrolyte self-energy (\cref{eq:instantaneous_self_energy_pe})
\begin{align}
u_{\mathrm{p}}^{\mathrm{inst}}(\mathcal R,\boldsymbol{\alpha})\equiv 
\frac12\int\mathrm{d}\mathbf{r}\,\mathrm{d}\mathbf{r}'\,\hat\rho^{\mathrm{chg}}_{\boldsymbol{\alpha}1}(\mathbf{r})\,G\left(\mathbf{r}-\mathbf{r}'\right)\,\hat\rho^{\mathrm{chg}}_{\boldsymbol{\alpha}1}\left(\mathbf{r}'\right).
\label{eq:si:instantaneous_self-energy}
\end{align}
The instantaneous charge density of a weak polyacid chain is given by 
\begin{align}
    \hat\rho^{\mathrm{chg}}_{\boldsymbol{\alpha}1}(\mathbf{r})=-\sum_{j=1}^N\alpha_jh\left(\mathbf{r}-\mathbf{R}_j\right),
    \label{eq:si:instantaneous_charge_density}
\end{align}
where $\mathbf{R}_j$ is the position of monomer $j$.
Inserting \cref{eq:si:instantaneous_charge_density} into \cref{eq:si:instantaneous_self-energy} allows us to rewrite the instantaneous self-energy as a sum over all pairs of monomers,
\begin{align}
        u_{\mathrm{p}}^{\mathrm{inst}}(\mathcal R,\boldsymbol{\alpha}) = \frac{1}{2}\sum_{j=1}^{N}\sum_{m=1}^{N}\alpha_j\alpha_m U\left(\mathbf{R}_j-\mathbf{R}_m\right),
        \label{eq:si_u_inst}
\end{align}
where $U$ is the effective, screened electrostatic interaction between two ionized monomers:
\begin{align}
        \begin{split}
            U(\mathbf{r}) &\equiv \left(h * G * h\right)(\mathbf{r}) = \int\frac{\mathrm{d}\mathbf{k}}{(2\pi)^3}\,e^{i\mathbf{k}\cdot\mathbf{r}}\,\tilde{U}(k),\\
            \tilde{U}(k) &= \tilde{h}^2(k)\tilde{G}(k) = \frac{\tilde{h}^2(k)}{\epsilon\left[k^2+\tilde{\kappa}^2(k)\right]}.
            \label{eq:si_pair_potential}
        \end{split}
\end{align}
Next, we isolate the self-interaction terms ($j=m$) in \cref{eq:si_u_inst}.
We have $\alpha_j^2=\alpha_j$ and $U(\mathbf{0})/2=\left(h * G * h\right)(\mathbf{0})/2 =u$ with the self-energy $u$ of a monovalent ion. 
Hence, the instantaneous self-energy becomes
\begin{align}
\begin{split}
    u_{\mathrm{p}}^{\mathrm{inst}}(\mathcal R,\boldsymbol{\alpha}) &= u\sum_{j=1}^{N}\alpha_j + \sum_{j<m}\alpha_j\alpha_m U\left(\mathbf{R}_j-\mathbf{R}_m\right)\\
    &= u\alpha N + \sum_{j<m}\alpha_j\alpha_m U\left(\mathbf{R}_j-\mathbf{R}_m\right).
    \label{eq:si_u_inst_split}
\end{split}
\end{align}
Inserting \cref{eq:si_u_inst_split} into \cref{eq:si_partition_function} results in the representation of the renormalized single-chain partition function given in the main text (\cref{eq:single_chain_partition_function_homogeneous,eq:full_hamiltonian,eq:effective_monomer_weight}):
\begin{align}
            \left\langle \mathcal Q_{\mathrm{p}}\right\rangle &= e^{-NW}\sum_{\boldsymbol{\alpha}}\int\mathcal D\mathcal R\,e^{-H},\\
            H &\equiv H_{\mathrm{B}1} + \sum_{j<m}\alpha_j\alpha_m U\left(\mathbf{R}_j-\mathbf{R}_m\right) - \ln \left(\overline{g}\right)\sum_{j=1}^{N}\alpha_j,\label{eq:si:single_chain_hamiltonian}\\
            \overline{g} &\equiv g\,e^{\psi-u} = 10^{\mathrm{pH}^{\mathrm{res}}-\mathrm{p}K_{\mathrm{a}}}\exp\left[\psi-\left(u-u^{\ominus}\right)\right].
\end{align}
Like in our earlier work,\cite{beyerSequenceSpecificTheoryChargeRegulating2026} we have included all terms that couple linearly to the degree of ionization in the effective Hamiltonian to simplify the notation.
The functional form of the bond Hamiltonian $H_{\mathrm{B}1}$ is in principle arbitrary; in the following, we use a Gaussian chain model,
\begin{align}
    H_{\mathrm{B}1} = \frac{3}{2l^2}\sum_{j=2}^{N}\left(\mathbf{R}_j-\mathbf{R}_{j-1}\right)^2,
        \label{eq:si_bonds}
\end{align}
with the bare Kuhn length $l$.

\subsection{Trial Hamiltonian and Variational Condition}
\label{sec:esi:trial_hamiltonian}
The RGFT for weak polyelectrolytes requires us to solve the renormalized single-chain problem defined above in order to obtain the average degree of ionization, $\left\langle\alpha\right\rangle$, and the single-chain charge-charge structure factor, $S_{\mathrm{p}}^{\mathrm{chg}}$.
To approximate these quantities, we map the full Hamiltonian $H$ to the trial Hamiltonian\cite{beyerSequenceSpecificTheoryChargeRegulating2026}
\begin{align}
        H_0 = \frac{3}{2l_{\mathrm{r}}^2}\sum_{j=2}^{N}\left(\mathbf{R}_j-\mathbf{R}_{j-1}\right)^2 + \sum_{j=1}^N \alpha_j\phi_j.
        \label{eq:si_trial_hamiltonian}
\end{align}
Here, the renormalized Kuhn length $l_{\mathrm{r}}$ and the $N$ site fields $\phi_1,\phi_2,...,\phi_N$ are variational parameters that are determined using the Edwards--Singh variational method introduced below.\cite{edwardsSizePolymerMolecule1979}

Because $H_0$ decouples chain conformations and ionization states, averages of products $A(\mathcal R,\boldsymbol{\alpha})=a(\mathcal R)\,b(\boldsymbol{\alpha})$ with respect to the weight $e^{-H_0}$ factorize into averages over conformations ($\left\langle ...\right\rangle_{\mathcal{R}}$) and ionization states ($\left\langle ...\right\rangle_{\boldsymbol{\alpha}}$):\cite{beyerSequenceSpecificTheoryChargeRegulating2026}
\begin{align}
    \left\langle a(\mathcal R)\,b(\boldsymbol{\alpha})\right\rangle_0 = \left\langle a\right\rangle_{\mathcal{R}} \left\langle b\right\rangle_{\boldsymbol{\alpha}}.
    \label{eq:si_factorization}
\end{align}
Note that in this derivation, we use the notation $\left\langle a(\mathcal R)\,b(\boldsymbol{\alpha})\right\rangle_0$ for averages with respect to $e^{-H_0}$.
In the main text, the subscript was dropped to simplify the notation.
In addition to the factorization in \cref{eq:si_factorization}, ionization states of different sites are also independent and we get
\begin{align}
        \left\langle \alpha_j\right\rangle_{\boldsymbol{\alpha}} &= \frac{1}{1+e^{\phi_j}},\\
        \left\langle \alpha_j\alpha_m\right\rangle_{\boldsymbol{\alpha}} &= \delta_{j,m}\left\langle \alpha_j\right\rangle_{\boldsymbol{\alpha}}+\left\langle \alpha_j\right\rangle_{\boldsymbol{\alpha}}\left\langle \alpha_m\right\rangle_{\boldsymbol{\alpha}}\left(1-\delta_{j,m}\right),\label{eq:si:correlation_alpha}\\
        \sigma_j^2&\equiv\left\langle \alpha_j^2\right\rangle_{\boldsymbol{\alpha}}-\left\langle \alpha_j\right\rangle_{\boldsymbol{\alpha}}^2 = \left\langle \alpha_j\right\rangle_{\boldsymbol{\alpha}}\left(1-\left\langle \alpha_j\right\rangle_{\boldsymbol{\alpha}}\right).\label{eq:si:variance_alpha}
\end{align}
Conformational averages follow from the properties of an ideal Gaussian chain with renormalized Kuhn length $l_{\mathrm{r}}$:\cite{doi1988theory}
\begin{align}
            \left\langle e^{i\mathbf{k}\cdot\left(\mathbf{R}_j-\mathbf{R}_m\right)}\right\rangle_{\mathcal{R}} &= \exp\left(-\frac{k^2l_{\mathrm{r}}^2\left|j-m\right|}{6}\right),\label{eq:si:characteristic_function_gaussian}\\
            \left\langle \left(\mathbf{R}_j-\mathbf{R}_m\right)^2\right\rangle_{\mathcal{R}} &= \left|j-m\right|l_{\mathrm{r}}^2.
\end{align}
Combining \cref{eq:si_factorization,eq:si:correlation_alpha,eq:si:characteristic_function_gaussian} with the definition of the single-chain charge-charge structure factor (\cref{eq:single_chain_structure_factor_definition}), we obtain \cref{eq:structure_factor_closure} of the main text:
\begin{widetext}
\begin{align}
\begin{split}
\tilde{S}_{\mathrm{p}}^{\mathrm{chg}}(k) &= \tilde{h}^2(k)\sum_{j=1}^{N}\sum_{m
=1}^{N}\left\langle\alpha_j\alpha_m\,e^{i\mathbf{k}\cdot\left(\mathbf{R}_j-\mathbf
{R}_m\right)}\right\rangle_0\\
&= \tilde{h}^2(k)\sum_{j=1}^{N}\sum_{m=1}^{N}\left\langle\alpha_j\alpha_m\right\rangle_{\boldsymbol{\alpha}}\left\langle e^{i\mathbf{k}\cdot\left(\mathbf{R}_j-\mathbf{R}_m\right)}\right\rangle_{\mathcal R}\\
&= \tilde{h}^2(k)\left[\sum_{j=1}^{N}\left\langle \alpha_j\right\rangle_{\boldsymbol{\alpha}}+2\sum_{j<m}\left\langle \alpha_j\right\rangle_{\boldsymbol{\alpha}}\left\langle \alpha_m\right\rangle_{\boldsymbol{\alpha}}\exp\left(-\frac{k^2l_{\mathrm{r}}^2\left|j-m\right|}{6}\right)\right].
\end{split}
\end{align}
\end{widetext}

To determine the variational parameters $l_{\mathrm{r}}$ and $\phi_j$ of the trial Hamiltonian $H_0$, we use the method introduced by Edwards and Singh.\cite{edwardsSizePolymerMolecule1979}
We expand the expectation value of an arbitrary observable $A$ with respect to the weight $e^{-H}$ to first order in $H-H_0$:
\begin{widetext}
\begin{align}
    \left\langle A\right\rangle = \left\langle A\right\rangle_0+\underbrace{\left\langle A\right\rangle_0\left\langle H-H_0\right\rangle_0-\left\langle A\left(H-H_0\right)\right\rangle_0}_{\equiv \operatorname{Cov}_0\left(A,H_0-H\right)} + \mathcal{O}\left(\left(H-H_0\right)^2\right).
\end{align}
The Edwards--Singh variational condition consists of setting the first-order correction---corresponding to the covariance---equal to zero:
\begin{align}
    \operatorname{Cov}_0\left(A,H_0-H\right) = 0.
    \label{eq:si_condition}
\end{align}
Following our earlier work,\cite{beyerSequenceSpecificTheoryChargeRegulating2026} we apply this variational condition to $N+1$ observables: the squared end-to-end distance $R_{\mathrm{ee}}^2\equiv\left(\mathbf{R}_N-\mathbf{R}_1\right)^2$ and the degrees of ionization of the $N$ monomers, $\alpha_1,\dots,\alpha_N$.
Using \cref{eq:si:single_chain_hamiltonian,eq:si_bonds,eq:si_trial_hamiltonian}, the difference of the Hamiltonians reads
\begin{align}
    H_0-H = \underbrace{\frac{3}{2}\left(\frac{1}{l_{\mathrm{r}}^2}-\frac{1}{l^2}\right)\sum_{j=2}^{N}\left(\mathbf{R}_j-\mathbf{R}_{j-1}\right)^2}_{\text{bond terms}}
    + \underbrace{\sum_{j=1}^N\alpha_j\left(\phi_j+\ln \overline{g}\right)}_{\text{one-body ionization terms}}
    - \underbrace{\sum_{j<m}\alpha_j\alpha_m U\left(\mathbf{R}_j-\mathbf{R}_m\right)}_{\text{pair interaction terms}}.
    \label{eq:si_difference}
\end{align}
\end{widetext}
The variational conditions for the squared end-to-end distance and the degrees of ionization are derived in \cref{sec:si:renormalized_kuhn_length,sec:si:mean_fields}, respectively.

\subsection{Renormalized Kuhn Length}
\label{sec:si:renormalized_kuhn_length}

In this subsection, we apply the Edwards--Singh variational condition (\cref{eq:si_condition}) to the squared end-to-end distance $R_{\mathrm{ee}}^2$.
The bond and pair interaction terms are evaluated analogously to the calculation of Sawle and Ghosh for a continuous chain with fixed charges and Debye--H\"uckel interactions.\cite{sawleTheoreticalMethodCompute2015}

\subsubsection{Bond Terms}
We first evaluate the covariance of $R_{\mathrm{ee}}^2$ and the bond terms.
To simplify the calculations, we introduce bond vectors 
\begin{align}
    \mathbf{b}_j\equiv\mathbf{R}_j-\mathbf{R}_{j-1},
\end{align}
which allow us to rewrite the bond terms in $H_0-H$,
\begin{align}
    \frac{3}{2}\left(\frac{1}{l_{\mathrm{r}}^2}-\frac{1}{l^2}\right)\sum_{j=2}^{N}\left(\mathbf{R}_j-\mathbf{R}_{j-1}\right)^2 = \frac{3}{2}\left(\frac{1}{l_{\mathrm{r}}^2}-\frac{1}{l^2}\right)\sum_{j=2}^{N}\mathbf{b}_j^2,
    \label{eq:si:bonded_terms_bond_vectors}
\end{align}
and the squared end-to-end distance,
\begin{align}
    R_{\mathrm{ee}}^2 = \sum_{k=2}^N\sum_{m=2}^N\mathbf{b}_k\cdot \mathbf{b}_m.
    \label{eq:si:end_to_end_bond_vectors}
\end{align}
Under the distribution $e^{-H_0}$ generated by the trial Hamiltonian $H_0$, the bond vectors are independent Gaussian variables with zero mean and, using Wick's theorem, we get
\begin{align}
    \left\langle \mathbf{b}_j^2\right\rangle_{\mathcal R}&=l_{\mathrm{r}}^2,\\
    \left\langle \left(\mathbf{b}_j^2\right)^2\right\rangle_{\mathcal R}&=\frac{5l_{\mathrm{r}}^4}{3},\\
    \operatorname{Cov}_{\mathcal R}\left(\mathbf{b}_k\cdot \mathbf{b}_m,\mathbf{b}_j^2\right) &= \delta_{j,k}\delta_{j,m}\frac{2l_{\mathrm{r}}^4}{3}.\label{eq:si:covariance_bond_vectors}
\end{align}
Using \cref{eq:si:bonded_terms_bond_vectors,eq:si:end_to_end_bond_vectors,eq:si:covariance_bond_vectors}, we get the following expression for the covariance of the squared end-to-end distance and the bond terms:
\begin{widetext}
\begin{align}
\begin{split}
    \operatorname{Cov}_0\left(R_{\mathrm{ee}}^2,\frac{3}{2}\left(\frac{1}{l_{\mathrm{r}}^2}-\frac{1}{l^2}\right)\sum_{j=2}^{N}\mathbf{b}_j^2\right) &= \frac{3}{2}\left(\frac{1}{l_{\mathrm{r}}^2}-\frac{1}{l^2}\right)\sum_{k=2}^N\sum_{m=2}^N\sum_{j=2}^{N}\operatorname{Cov}_{\mathcal R}\left(\mathbf{b}_k\cdot \mathbf{b}_m,\mathbf{b}_j^2\right)\\
    &= (N-1)l_{\mathrm{r}}^4\left(\frac{1}{l_{\mathrm{r}}^2}-\frac{1}{l^2}\right).
    \label{eq:si_kuhn_bonds}
\end{split}
\end{align}

\subsubsection{One-Body Ionization Terms}
Because the one-body ionization terms are independent of the chain conformation, their covariance with the squared end-to-end distance vanishes by \cref{eq:si_factorization}:\cite{beyerSequenceSpecificTheoryChargeRegulating2026}
\begin{align}
\operatorname{Cov}_0\left(R_{\mathrm{ee}}^2,\sum_{j=1}^N\alpha_j\left(\phi_j+\ln \overline{g}\right)\right) = 0.
\label{eq:si_kuhn_one_body}
\end{align}

\subsubsection{Pair Interaction Terms}
To evaluate the covariance of $R_{\mathrm{ee}}^2$ and the pair interaction terms, we split the squared end-to-end distance,
\begin{align}
R_{\mathrm{ee}}^2=\mathbf{a}^2+\mathbf{s}^2+\mathbf{c}^2+2\left(\mathbf{a}\cdot\mathbf{s}+\mathbf{a}\cdot\mathbf{c}+\mathbf{s}\cdot\mathbf{c}\right),
\end{align}
with $\mathbf{a}\equiv\mathbf{R}_j-\mathbf{R}_1$, $\mathbf{s}\equiv\mathbf{R}_m-\mathbf{R}_j$, and $\mathbf{c}\equiv\mathbf{R}_N-\mathbf{R}_m$.
Only the term $\mathbf{s}^2=\left(\mathbf{R}_j-\mathbf{R}_m\right)^2$ contributes to the covariance with the pair interaction terms.
This covariance therefore reads
\begin{align}
\begin{split}
    &\operatorname{Cov}_0\left(R_{\mathrm{ee}}^2,\sum_{j<m}\alpha_j\alpha_mU\left(\mathbf{R}_j-\mathbf{R}_m\right)\right)\\
    ={}& \sum_{j<m}\left\langle \alpha_j\alpha_m\right\rangle_{\boldsymbol{\alpha}}\left\{\left\langle\left(\mathbf{R}_j-\mathbf{R}_m\right)^2U\left(\mathbf{R}_j-\mathbf{R}_m\right)\right\rangle_{\mathcal R}-\left\langle\left(\mathbf{R}_j-\mathbf{R}_m\right)^2\right\rangle_{\mathcal R}\left\langle U\left(\mathbf{R}_j-\mathbf{R}_m\right)\right\rangle_{\mathcal R}\right\}\\
    ={}& \sum_{j<m}\left\langle \alpha_j\alpha_m\right\rangle_{\boldsymbol{\alpha}}\int\frac{\mathrm{d}\mathbf{k}}{(2\pi)^3}\, \tilde{U}(k)\left\{\left\langle\left(\mathbf{R}_j-\mathbf{R}_m\right)^2e^{i\mathbf{k}\cdot\left(\mathbf{R}_j-\mathbf{R}_m\right)}\right\rangle_{\mathcal R}-\left\langle\left(\mathbf{R}_j-\mathbf{R}_m\right)^2\right\rangle_{\mathcal R}\left\langle e^{i\mathbf{k}\cdot\left(\mathbf{R}_j-\mathbf{R}_m\right)}\right\rangle_{\mathcal R}\right\}\\
    ={}& -\sum_{j<m}\left\langle \alpha_j\alpha_m\right\rangle_{\boldsymbol{\alpha}}\int\frac{\mathrm{d}\mathbf{k}}{(2\pi)^3}\, \tilde{U}(k)\left\{\nabla_\mathbf{k}^2+\left\langle\left(\mathbf{R}_j-\mathbf{R}_m\right)^2\right\rangle_{\mathcal R}\right\}\left\langle e^{i\mathbf{k}\cdot\left(\mathbf{R}_j-\mathbf{R}_m\right)}\right\rangle_{\mathcal R}\\
    ={}& -\sum_{j<m}\left\langle \alpha_j\alpha_m\right\rangle_{\boldsymbol{\alpha}}\int\frac{\mathrm{d}\mathbf{k}}{(2\pi)^3}\, \tilde{U}(k)\left\{\nabla_\mathbf{k}^2+\left|j-m\right|l_{\mathrm{r}}^2\right\}\exp\left(-\frac{k^2l_{\mathrm{r}}^2\left|j-m\right|}{6}\right)\\
    ={}& -\frac{l_{\mathrm{r}}^4}{9}\sum_{j<m}\left\langle \alpha_j\right\rangle_{\boldsymbol{\alpha}}\left\langle\alpha_m\right\rangle_{\boldsymbol{\alpha}}(j-m)^2K_{jm}\left(l_{\mathrm{r}}\right).
    \label{eq:si_kuhn_interactions_1}
\end{split}
\end{align}
\end{widetext}
Here, we introduced the coupling matrix $K$ with elements
\begin{align}
    \begin{split}
        K_{jm}\left(l_{\mathrm{r}}\right) &\equiv \int\frac{\mathrm{d}\mathbf{k}}{(2\pi)^3}\,k^2\,\tilde{U}(k)\exp\left(-\frac{k^2l_{\mathrm{r}}^2\left|j-m\right|}{6}\right)\\
        &= \frac{1}{2\pi^2}\int_0^\infty\mathrm{d}k\,k^4\,\tilde{U}(k)\exp\left(-\frac{k^2l_{\mathrm{r}}^2\left|j-m\right|}{6}\right).
        \label{eq:si_K}
    \end{split}
\end{align}

\subsubsection{Variational Equation}
Combining \cref{eq:si_kuhn_bonds,eq:si_kuhn_one_body,eq:si_kuhn_interactions_1}, the variational condition for $R_{\mathrm{ee}}^2$ reads
\begin{align}
    \frac{1}{l^2}-\frac{1}{l_{\mathrm{r}}^2} = \frac{1}{9(N-1)}\sum_{j<m}\left\langle \alpha_j\right\rangle_{\boldsymbol{\alpha}}\left\langle\alpha_m\right\rangle_{\boldsymbol{\alpha}}(j-m)^2K_{jm},
    \label{eq:si_kuhn_result}
\end{align}
which is \cref{eq:renormalized_kuhn_length} given in the main text.

\subsection{Site Fields}
\label{sec:si:mean_fields}
We now apply the Edwards--Singh variational condition (\cref{eq:si_condition}) to the degree of ionization $\alpha_j$ of site $j$.

\subsubsection{Bond Terms}
The bond terms are independent of the ionization state; the covariance with $\alpha_j$ vanishes due to the factorization property (\cref{eq:si_factorization}):
\begin{align}
        \operatorname{Cov}_0\left(\alpha_j,\frac{3}{2}\left(\frac{1}{l_{\mathrm{r}}^2}-\frac{1}{l^2}\right)\sum_{m=2}^{N}\left(\mathbf{R}_m-\mathbf{R}_{m-1}\right)^2\right) = 0.
        \label{eq:si_mf_bonds}
\end{align}

\subsubsection{One-Body Ionization Terms}
The one-body ionization terms are linear in the site degrees of ionization; using \cref{eq:si:correlation_alpha,eq:si:variance_alpha} we get the following expression for the covariance:
\begin{widetext}
\begin{align}
\begin{split}
    \operatorname{Cov}_0\left(\alpha_j,\sum_{m=1}^N \alpha_m\left(\phi_m+\ln \overline{g}\right)\right)
    &=\sum_{m=1}^N\left\{\left\langle \alpha_j\alpha_m\right\rangle_{\boldsymbol{\alpha}}-\left\langle \alpha_j\right\rangle_{\boldsymbol{\alpha}}\left\langle \alpha_m\right\rangle_{\boldsymbol{\alpha}}\right\}\left(\phi_m+\ln \overline{g}\right)\\
    &=\sigma_j^2\left(\phi_j+\ln \overline{g}\right).
    \label{eq:si_mf_one_body}
\end{split}
\end{align}

\subsubsection{Pair Interaction Terms}
The pair interaction terms depend on the site degrees of ionization quadratically; we therefore get a three-site correlation function that can be simplified as shown in our earlier work:\cite{beyerSequenceSpecificTheoryChargeRegulating2026}
\begin{align}
\begin{split}
\operatorname{Cov}_0\left(\alpha_j,\sum_{m<n}\alpha_m\alpha_nU\left(\mathbf{R}_m-\mathbf{R}_n\right)\right) &= \sum_{m<n}\left\{\left\langle \alpha_j\alpha_m\alpha_n\right\rangle_{\boldsymbol{\alpha}}-\left\langle \alpha_j\right\rangle_{\boldsymbol{\alpha}}\left\langle\alpha_m\alpha_n\right\rangle_{\boldsymbol{\alpha}}\right\}\left\langle U\left(\mathbf{R}_m-\mathbf{R}_n\right)\right\rangle_{\mathcal{R}}\\
&= \sum_{m<n}\sigma_j^2\left\{\delta_{j,m}\left\langle \alpha_n\right\rangle_{\boldsymbol{\alpha}}+\delta_{j,n}\left\langle \alpha_m\right\rangle_{\boldsymbol{\alpha}}\right\}\left\langle U\left(\mathbf{R}_m-\mathbf{R}_n\right)\right\rangle_{\mathcal{R}}\\
&= \sigma_j^2\sum_{m\neq j}\left\langle \alpha_m\right\rangle_{\boldsymbol{\alpha}}J_{jm}\left(l_{\mathrm{r}}\right).
\label{eq:si_mf_interactions_2}
\end{split}
\end{align}
\end{widetext}
Here, we defined the symmetric coupling matrix $J$ with elements
\begin{align}
\begin{split}
    J_{jm}\left(l_{\mathrm{r}}\right) &\equiv \left\langle U\left(\mathbf{R}_j-\mathbf{R}_m\right)\right\rangle_{\mathcal{R}}\\
    &= \int\frac{\mathrm{d}\mathbf{k}}{(2\pi)^3}\, \tilde{U}(k)\left\langle e^{i\mathbf{k}\cdot\left(\mathbf{R}_j-\mathbf{R}_m\right)}\right\rangle_{\mathcal{R}}\\
    &= \frac{1}{2\pi^2}\int_0^\infty\mathrm{d}k\,k^2\,\tilde{U}(k)\exp\left(-\frac{k^2l_{\mathrm{r}}^2\left|j-m\right|}{6}\right).
\end{split}
\end{align}

\subsubsection{Variational Equations}
Combining \cref{eq:si_mf_bonds,eq:si_mf_one_body,eq:si_mf_interactions_2}, the variational condition for $\alpha_j$ reads (note the minus sign in the pair interaction term):
\begin{align}
        \sigma_j^2\left[\phi_j+\ln \overline{g}-\sum_{m\neq j}\left\langle \alpha_m\right\rangle_{\boldsymbol{\alpha}}J_{jm}\right]=0.
\end{align}
Because $\sigma_j^2>0$ for any finite $\phi_j$, this equation reduces to \cref{eq:mean_fields} given in the main text:
\begin{align}
    \phi_j = -\ln \overline{g} + \sum_{m\neq j}\left\langle \alpha_m\right\rangle_{\boldsymbol{\alpha}}J_{jm}.
    \label{eq:si_mf_result}
\end{align}

\renewcommand{\bibsection}{\section*{References}}
\bibliography{RGFT_Weak_PE,additional_refs}

\end{document}